\documentclass[prc,aps,superscriptaddress,twocolumn,linenumbers,driverfallback=dvips]{revtex4}
\usepackage{feynmp}
\usepackage{amsmath}
\usepackage{amssymb}
\usepackage{graphicx}
\usepackage{subfigure}
\usepackage{hyperref}
\usepackage{bm,bbm}
\usepackage{color}
\usepackage{float}
\usepackage{mhchem}
\usepackage{epstopdf}
\usepackage{threeparttable}
\usepackage{supertabular}
\usepackage{lineno}
\usepackage{tabularx}
\usepackage{booktabs}
\usepackage[normalem]{ulem}
\newcommand{\note}[1]{}% helper to keep notes silent (unused)
\newcommand{\Rmnum}[1]{\expandafter\@slowromancap\romannumeral #1@}
\allowdisplaybreaks[3]

\begin{document}

\title{Dyson-Schwinger equation studies of neutron star matter: Roles of vertex corrections and momentum dependence of renormalization functions}

\author{Zhao-Kun Yang}
\affiliation{Department of Modern Physics, University of Science and
Technology of China, Hefei, Anhui 230026, P. R. China}
\author{Jie Huang}
\affiliation{Department of Modern Physics, University of Science and
Technology of China, Hefei, Anhui 230026, P. R. China}
\author{Hao-Fu Zhu}
\altaffiliation{Corresponding author: darwinz@ustc.edu.cn}
\affiliation{CAS Key Laboratory for Research in Galaxies and
Cosmology, Department of Astronomy, University of Science and
Technology of China, Hefei, Anhui 230026, China}\affiliation{School
of Astronomy and Space Science, University of Science and Technology
of China, Hefei, Anhui 230026, China}
\author{Guo-Zhu Liu}
\altaffiliation{Corresponding author: gzliu@ustc.edu.cn}
\affiliation{Department of Modern Physics, University of Science and
Technology of China, Hefei, Anhui 230026, P. R. China}

\begin{abstract}
Dyson-Schwinger equations provide a nonperturbative field-theoretical framework to incorporate quantum many-body effects in dense matter beyond conventional relativistic mean-field theory. In a recent work [Phys. Rev. C 110, 035810 (2024)], this framework was adopted to investigate the influence of nuclear quantum many-body effects on the equation of state of neutron stars, where the momentum dependence of renormalization functions $A_{0,1,2}(p_0,|\mathbf{p}|)$ and the vertex corrections to the nucleon self-energy were omitted. Those calculations gave rise to predictions broadly consistent with astrophysical observations but tended to yield overly large neutron-star radii and excessively high tidal deformabilities, in part due to the lack of a self-consistent core-crust treatment. To quantify the uncertainties from such approximations and improve the theoretical description, here we relax both simplifications and solve the coupled equations of $A_{0,1,2}(p_0,|\mathbf{p}|)$ with full frequency-momentum dependence together with the lowest-order vertex corrections. We refit the parameters of quantum hadrodynamics models, constrained by the empirical saturation properties of nuclear matter. We furthermore implement smooth matching between the core and realistic crust equations of state. With the resulting unified equation of state, we compute the mass--radius relation of neutron stars and the tidal deformability $\Lambda_{1.4}$. Our theoretical results are in reasonable agreement with astrophysical observations. In particular, our models produce neutron-star radii compatible with the extremely small radius ($R \approx 10.4\,\mathrm{km}$) of the recently observed ultra-low-mass neutron star HESS J1731-347 ($M \approx 0.77\,M_\odot$). Remarkably, the same models support a maximum neutron-star mass up to $M_{\mathrm{TOV}} \approx 2.50\,M_\odot$, which can accommodate all currently known massive neutron stars. These findings highlight that the proper treatment of nuclear many-body effects underpins the high-density stiffness required for massive neutron stars, while self-consistent core-crust matching is essential to attain the soft low-density behavior needed to reproduce the compact radii of such ultra-low-mass neutron stars.
\end{abstract}

\maketitle

%%%%%%%%%%%%%%%%%%%%%%%%%%%%%Main Body%%%%%%%%%%%%%%%%%%%%%%%%%%%%%%%%%%%%%

\section{Introduction}\label{sec:introduction}

A universal characteristic of all interacting many fermion systems is the presence of quantum many-body effects. In condensed-matter systems, such effects have been extensively investigated for decades~\cite{Waleckabook, Colemanbook}. For instance, the electron-phonon couplings in various metals and alloys can lead to a broad variety of correlated phenomena, including quasiparticle mass renormalization~\cite{Grimvall76}, charge density wave~\cite{Pouget16}, and superconductivity~\cite{Migdal58, Eliashberg60}. Noticeably, observable quantities receive substantial many-body corrections even when the dimensionless electron-phonon coupling parameters are as small as $\lambda \approx (0.2$-$0.5)$. By comparison, the dimensionless nucleon-meson coupling parameters in quantum hadrodynamics (QHD) models for cold dense matter~\cite{Walecka74,Serot92} are normally of the order of $\approx 10$, much larger than the typical values of $\lambda$ for electron-phonon systems. It is therefore reasonable to expect the strong nucleon-meson couplings to result in significant many-body correlation effects. These effects should be properly encoded into the equation of state (EOS) of infinite nuclear matter and neutron star (NS) matter. However, the widely used relativistic mean-field theory (RMFT) for QHD models neglects the dynamics of mesons and thus does not include such effects~\cite{Glendenningbook}.

Efforts to go beyond the Hartree (mean-field) approximation in relativistic nuclear matter have a long history. In the 1980s, Horowitz and Serot developed a relativistic Hartree-Fock (RHF) framework~\cite{Horowitz82a,Horowitz82b,Horowitz83}, which retains the exchange (Fock) contributions to the nucleon self-energy but is restricted to the on-shell approximation, thereby neglecting the full frequency dependence. In 1994, Nakano \textit{et al.} proposed a nuclear Schwinger-Dyson (NSD) formalism~\cite{Nakano94a,Nakano94b} to capture the non-perturbative dynamics with dressed mesons. Their initial calculations were carried out under the bare-vertex approximation within a linear $\sigma$-$\omega$ model and yielded an overestimated compressible modulus ($K \approx 541\,\text{MeV}$). While this formalism was later extended to include ladder diagrams via vertex corrections~\cite{Nakano02}, the implementation relied on a constant vertex approximation, which discarded the frequency-momentum dependence. Consequently, the resulting compressible modulus ($K \approx 387\,\text{MeV}$) remained substantially higher than the widely accepted range of $(200$-$300)\,\text{MeV}$, indicating that the empirical saturation properties were still not quantitatively reproduced.

Motivated by these pioneering efforts to account for beyond-mean-field correlations, in a recent work~\cite{Zhu24}, two of the authors applied the non-perturbative Dyson-Schwinger (DS) equation formalism \cite{Itzykson, Roberts94, Roberts00, Liu21} to incorporate the quantum many-body effects caused by strong nucleon-meson couplings into the EOS of cold dense matter and used the results to calculate the NS mass-radius ($M$-$R$) relation and other observable quantities. Within this framework~\cite{Zhu24}, QHD models are treated as genuine quantum field theories. Many-body effects are determined by solving the self-consistent DS equation for the nucleon propagator $G(p)$, where $p \equiv (p_{0},|\mathbf{p}|)$ denotes the nucleon energy-momentum. The Landau quasiparticle damping, nucleon velocity renormalization, and nucleon mass renormalization are embodied in three renormalization functions $A_{0}(p_{0},|\mathbf{p}|)$, $A_{1}(p_{0},|\mathbf{p}|)$, and $A_{2}(p_{0},|\mathbf{p}|)$, respectively. The DS equation for $G(p)$ is decomposed into three coupled integral equations of $A_{0}(p_{0},|\mathbf{p}|)$, $A_{1}(p_{0},|\mathbf{p}|)$, and $A_{2}(p_{0},|\mathbf{p}|)$. The solutions of these equations are substituted into the energy density $\varepsilon$ and pressure $P$ of dense matter, which gives rise to the interaction-renormalized EOS. Notably, within the same linear $\sigma$-$\omega$ model, our DS framework yields a reasonable compressible modulus of $K \approx 250\,\text{MeV}$~\cite{Zhu24}, successfully reproducing the empirical saturation properties.

The DS equation formalism was further generalized to include hyperon degrees of freedom in a subsequent study \cite{Zhu26}. When the many-body effects originating from nucleon-meson and hyperon-meson interactions are taken into account, the resulting maximum NS mass reaches $2.59\,M_{\odot}$, which is considerably larger than values obtained from standard RMFT computations~\cite{Glendenningbook}. Such a large maximum mass can accommodate all the massive NSs observed to date \cite{Demorest10, Antoniadis13, Cromartie19, Romani22}, offering a potential resolution to the hyperon puzzle~\cite{Chatterjee16, Tolos20}. This finding suggests that quantum many-body effects could play an important role in reconciling theoretical model predictions with astrophysical observations.

Nevertheless, the NS EOS obtained by our earlier DS equation calculations appears to be too stiff in the low density regime and produces overestimated NS radii and tidal deformabilities when compared against recent astrophysical constraints~\cite{Zhu24}. Two distinct simplifications could contribute to this discrepancy.

On the microscopic side, the DS-equation calculations presented in Ref.~\cite{Zhu24} utilized two main approximations. The first one is that the nucleon momentum is completely fixed at the Fermi momentum: $|\mathbf{p}| \rightarrow k^{}_{\mathrm{F}}$. Then the renormalization functions vary solely with the nucleon frequency, namely $A_{0,1,2}(p_{0},|\mathbf{p}|) \rightarrow A_{0,1,2}(p_{0}, k^{}_{\mathrm{F}})$. The second approximation neglects all vertex corrections to nucleon--meson couplings. Although these approximations substantially lower the computational burden, their validity is not guaranteed \textit{a priori}. For instance, the momentum dependence of three renormalization functions becomes important for quasiparticle states away from the Fermi surface, as these states can acquire a greatly expanded scattering phase space in the strong-coupling regime. On the other hand, vertex corrections can renormalize the effective nucleon-meson couplings for off-shell nucleons. Since QHD models typically employ large bare nucleon-meson coupling constants, sub-leading vertex contributions might be important and change the nucleon self-energy and thermodynamic properties. It is therefore necessary to quantitatively assess to what extent the NS EOS is modified by these previously omitted corrections.

On the macroscopic side, only the EOS for homogeneous nuclear core matter was considered in Ref.~\cite{Zhu24}, without a physically well-motivated connection between the core and crust regions. This simplification could be another potential origin of the overly stiff low-density EOS inside NSs.

At present, it remains unclear which of the above two simplifications constitutes the dominant source of the aforementioned deviations. In the present work, we choose to address both of them simultaneously. We will solve the DS integral equations of the nucleon propagator and the nucleon-meson vertex functions after including the momentum dependence of renormalization functions and the lowest-order vertex corrections. The resulting equations of $A_{0}(p_{0},|\mathbf{p}|)$, $A_{1}(p_{0},|\mathbf{p}|)$, and $A_{2}(p_{0},|\mathbf{p}|)$ are formally complex and cost a large amount of computational resources. We develop an efficient parallel algorithm \cite{Huang25} to numerically solve these equations and then use the obtained solutions to compute the EOS of cold dense matter. Our QHD model contains six tuning parameters, whose values are determined by fitting theoretical results to the empirical observables of saturated nuclear matter, including the saturation density $\rho^{}_{\mathrm{B}0}$, binding energy per nucleon $E_{\mathrm{b}}$, effective nucleon mass $m^{\ast}_{\mathrm{N}}$, compressible modulus $K$, symmetry energy $E_{\mathrm{s}}$, and symmetry energy slope $L_{\mathrm{s}}$. The fitted model parameters are then adopted to compute the EOS of asymmetric NS matter by enforcing the conditions of $\beta$ equilibrium and charge neutrality~\cite{Glendenningbook}. Using a self-consistent reconstruction of the low-density crust, we smoothly match it with the high-density core EOS to obtain a unified EOS, which ensures both thermodynamic consistency and a causal crust-core transition~\cite{Davis24, Davis25}.

% Our numerical solution confirms that the momentum dependence of the renormalization functions $A_{0,1,2}(p_0,|\mathbf{p}|)$ and the lowest-order vertex corrections are both quantitatively moderate. Although each ingredient introduces noticeable changes at the level of the bare parameters, their net influence on the NS EOS and on the computed observables is largely absorbed by the refitting to the saturation properties, so that the final results for the $M$-$R$ relation, the tidal deformability, and the maximum mass remain robust. We quantify this point in Sec.~\ref{sec:results} and discuss its physical origin in Sec.~\ref{sec:summary}.

Then we combine the resulting unified EOS for realistic NS matter with Tolman-Oppenheimer-Volkoff (TOV) equation~\cite{Tolman34, Oppenheimer39} to re-calculate the $M$-$R$ relations and other observable quantities. Our theoretical $M$-$R$ curves are in reasonable agreement with recent astrophysical constraints inferred from the Neutron Star Interior Composition Explorer (NICER) observations~\cite{Salmi24, Choudhury24, Mauviard25, Kini26, Mauviard26}. Depending on the concrete values of model parameters, the tidal deformability for a $1.4\,M_\odot$ NS can be as low as $\Lambda_{1.4} \approx 360$, which falls well within the constraint of $190^{+390}_{-120}$ derived from the gravitational-wave event GW170817~\cite{Abbott17, Abbott18}. The maximum mass predicted by our stiffest model is roughly $2.60\,M_\odot$, which is sufficient to account for the masses of all currently observed massive NSs. Meanwhile, our NS EOS can produce the extremely small radius ($R \approx 10.4\,\mathrm{km}$) of the ultra-low-mass NS HESS J1731-347 ($M \approx 0.77\,M_\odot$)~\cite{Doroshenko22}.

Based on our extensive calculations, the momentum dependence of renormalization functions $A_{0,1,2}(p_{0},|\mathbf{p}|)$ is found to be subdominant. Vertex corrections have a stronger influence and can considerably modify the dense-matter EOS, especially at high densities. In sharp contrast, proper core-crust matching dominates over these two contributions and yields a sizable reduction in low-mass NS radii as well as $\Lambda_{1.4}$. However, it is necessary to emphasize that the core-crust matching alone -- even when properly implemented -- cannot guarantee sufficient high-density stiffness of the EOS if quantum many-body effects are entirely omitted. Taken together, our results demonstrate that the appropriate inclusion of quantum many-body effects in nuclear matter combined with self-consistent core-crust matching enables the unified NS EOS to be sufficiently stiff at high densities while remaining soft in the low-density regime.

The rest of the paper is organized as follows. In Sec.~\ref{sec:dse}, we derive the DS equations of the renormalized nucleon propagator and the nucleon-meson vertex functions, and decompose these equations into three self-consistent integral equations of renormalization functions $A_{0}(p_{0},|\mathbf{p}|)$, $A_{1}(p_{0},|\mathbf{p}|)$, and $A_{2}(p_{0},|\mathbf{p}|)$. In Sec.~\ref{sec:results}, we calculate the EOS of nuclear matter and NS matter by using the results obtained in Sec.~\ref{sec:dse}. The EOS is then used to calculate several observable quantities of NSs, which are compared to recent astrophysical observations of a number of NSs. A brief summary is presented in Sec.~\ref{sec:summary} with a highlight of future research work.

\section{Dyson-Schwinger equations and equation of state of nuclear matter}\label{sec:dse}

The QHD model for dense matter to be investigated in this work has the same generic from as those of Ref.~\cite{Zhu24}. We consider the following generic $\sigma$-$\omega$-$\rho$-$\delta$ model
\cite{Glendenningbook}:
\begin{eqnarray}
\mathcal{L} &=& \overline{\psi}\left(i
\partial_{\mu}\gamma^{\mu} - m^{}_{\mathrm{N}}\right)\psi + \frac{1}{2}
\partial_{\mu}\sigma\partial^{\mu}\sigma - \frac{1}{2}m^{2}_{\sigma}
\sigma^{2} \nonumber \\
&& -\frac{1}{4}\omega_{\mu\nu}\omega^{\mu\nu} +
\frac{1}{2} m^{2}_{\omega}\omega_{\mu}\omega^{\mu} \nonumber \\
&& -\frac{1}{4}\bm{\rho}_{\mu\nu}\cdot\bm{\rho}^{\mu\nu} +
\frac{1}{2}m^{2}_{\rho}\bm{\rho}_{\mu}\cdot\bm{\rho}^{\mu}\nonumber \\
&& +\frac{1}{2}\partial_{\mu}\bm{\delta}\cdot \partial^{\mu}
\bm{\delta} - \frac{1}{2}m^{2}_{\delta}\bm{\delta}^{2} \nonumber \\
&& +g_{\sigma}\sigma\bar{\psi}\psi - g_{\omega}\omega_\mu
\overline{\psi}\gamma^{\mu}\psi \nonumber \\
&&-\frac{1}{2}g_{\rho}\bm{\rho}_{\mu}\cdot \bar{\psi}\bm{\tau}
\gamma^{\mu}\psi+ g_{\delta}\bm{\delta}\cdot \bar{\psi}
\bm{\tau}\psi, \label{eq:LWmodel}
\end{eqnarray}
where $\partial_{\mu}=(\partial_{t},\bm{\partial})$. The tensors
$\omega_{\mu\nu}$ and $\bm{\rho}_{\mu\nu}$ are
\begin{eqnarray}
\omega_{\mu\nu} &=& \partial_\mu\omega_{\nu} -
\partial_{\nu}\omega_\mu, \\
\bm{\rho}_{\mu\nu} &=& \partial_\mu \bm{\rho}_{\nu} -
\partial_{\nu}\bm{\rho}_\mu-g_{\rho}\bm{\rho}_\mu\times
\bm{\rho}_{\nu}.
\end{eqnarray}
The spinor $\psi$ has eight components for nuclear matter: $\psi
= (\psi_\mathrm{p}, \psi_\mathrm{n})^{T}$. Its conjugate is defined as $\bar{\psi} = \psi^{\dag}\gamma^{0}$. We consider the coupling of nucleons to four types of mesons: isoscalar scalar $\sigma$ meson, isoscalar vector $\omega$ meson, isovector vector $\rho$ meson, and isovector scalar $\delta$ meson. The bare nucleon mass is $m_{\mathrm{N}} =
939~$MeV and the rest meson masses are $m_{\sigma} = 550~$MeV,
$m_{\omega} = 783~$MeV, $m_{\rho} = 763~$MeV, and $m_{\delta}=980~$MeV.
As demonstrated in Ref.~\cite{Zhu24}, we exclude self-couplings and cross-couplings of meson fields in order to avoid instability difficulties. The impact of such couplings is integrated into the renormalized $\sigma$ meson mass, namely $m_{\sigma} \rightarrow m_{\sigma}^{\ast}$.

%The Pauli matrices $\bm{\tau}$ operate in the isospin space.
%Considering the rotational invariance around the third axis in
%isospin space, we only retain the isospin three-component of
%$\rho_{3}^{\mu}$ and that of $\delta_{3}$, namely neutral $\rho_{0}$
%and neutral $\delta_{0}$.

\begin{figure}[t]
\centering
\includegraphics[width=1.0\linewidth]{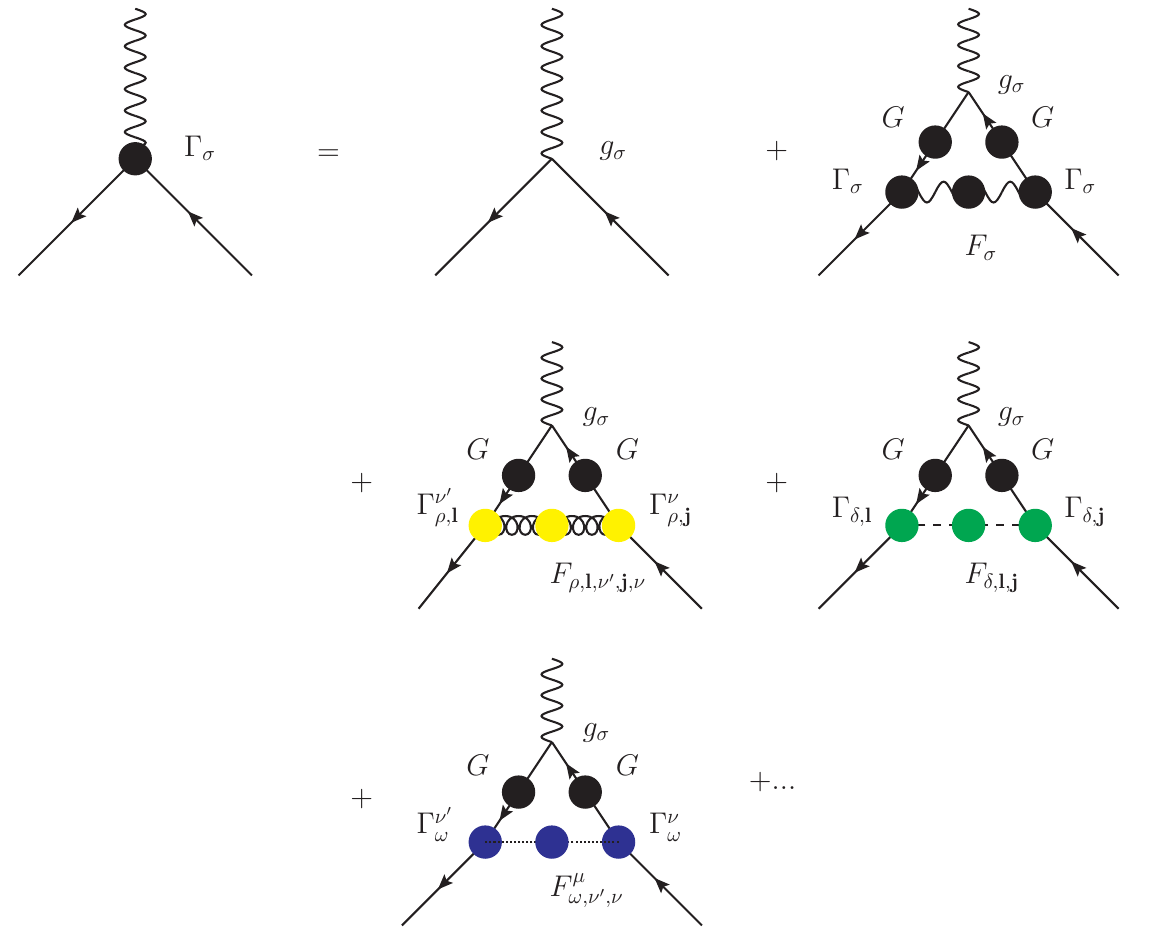}
\caption{Feynman diagrams for the DS equation of the $\sigma$-meson vertex function.\label{fig:GammaDS}}
\end{figure}

Starting from the above model, we derive the following DS equation for the nucleon propagator $G(p)$
\begin{eqnarray}
G^{-1}(p) &=& p_{\mu}\gamma^{\mu}-m_{\mathrm{N}} \nonumber \\
&& -i\int_{q}\Big[(-g_{\sigma})G(p+q)F_{\sigma}(q)\Gamma_{\sigma}(q,p)
\nonumber \\
&& +g_{\omega}\gamma^{\mu}G(p+q)F_{\omega,\mu,\nu}(q)\Gamma_{\omega}^{\nu}(q,p) \nonumber \\
&& +\frac{1}{2}g_{\rho}\tau_{\mathbf{i}}\gamma^{\mu}G(p+q)
F_{\rho,\mathbf{i},\mu,\mathbf{j},\nu}(q)\Gamma_{\rho,\mathbf{j}}^{\nu}(q,p) \nonumber\\
&& +(-g_{\delta})\tau_{\mathbf{i}}G(p+q)F_{\delta,\mathbf{i},\mathbf{j}}(q)\Gamma_{\delta,\mathbf{j}}(q,p)\Big],\label{eq:dsegp}
\end{eqnarray}
where $\int_{q} \equiv \int \frac{d^{4}q}{(2\pi)^{4}}$. The Green's function is an $8 \times 8$ matrix expressed in terms of tensor products of gamma matrices $\gamma^{\mu}$ and Pauli matrices $\bm{\tau}$ as basis elements. The identity matrices have been omitted. In Ref.~\cite{Zhu24}, the DS equation is solved under the bare vertex approximation. In this paper, we will quantitatively investigate the influence of higher-order contributions of all vertex functions. Following the standard field-theoretical formalism \cite{Itzykson, Roberts94, Roberts00, Liu21, Zhu24}, we obtain the DS equation for all the four nucleon-meson vertex functions:
\begin{eqnarray}
\Gamma_{\sigma} &=&-g_{\sigma}\Big[1+i\int\Big[
\Gamma_{\sigma}GF_{\sigma}G\Gamma_{\sigma} \nonumber\\
&& +\Gamma_{\omega}^{\nu'}GF_{\omega,\nu',\nu}G\Gamma_{\omega}^{\nu}
\nonumber \\
&& +\Gamma_{\rho,\mathbf{l}}^{\nu'}GF_{\rho,\mathbf{l},\nu',\mathbf{j},\nu}G\Gamma_{\rho,\mathbf{j}}^{\nu} \nonumber \\
&& +\Gamma_{\delta,\mathbf{l}}G F_{\delta,\mathbf{l},\mathbf{j}} G\Gamma_{\delta,\mathbf{j}}+...\Big]\Big],\nonumber \\
\Gamma_{\omega}^{\mu} &=& g_{\omega}\Big[\gamma^{\mu}+i\int \Big[\Gamma_{\sigma}G\gamma^{\mu}F_{\sigma}G\Gamma_{\sigma}
\nonumber \\
&& +\Gamma_{\omega}^{\nu'}G\gamma^{\mu} F_{\omega,\nu',\nu}G\Gamma_{\omega}^{\nu} \nonumber \\
&& +\Gamma_{\rho,\mathbf{l}}^{\nu'}G\gamma^{\mu} F_{\rho,\mathbf{l},\nu',\mathbf{j},\nu}G\Gamma_{\rho,\mathbf{j}}^{\nu}
\nonumber \\
&& +\Gamma_{\delta,\mathbf{l}}G\gamma^{\mu} F_{\delta,\mathbf{l},\mathbf{j}}G\Gamma_{\delta,\mathbf{j}} +...\Big]\Big],\nonumber\\
\Gamma_{\rho,\mathbf{i}}^{\mu} &=& \frac12g_{\rho} \Big[\tau_{\mathbf{i}}\gamma^{\mu}+i\int\Big[
\Gamma_{\sigma} G\tau_{\mathbf{i}}\gamma^{\mu}F_{\sigma} G\Gamma_{\sigma}
\nonumber \\
&& +\Gamma_{\omega}^{\nu'}G\tau_{\mathbf{i}} \gamma^{\mu}F_{\omega,\nu',\nu}G\Gamma_{\omega}^{\nu} \nonumber \\
&& +\Gamma_{\rho,\mathbf{l}}^{\nu'}G\tau_{\mathbf{i}} \gamma^{\mu}F_{\rho,\mathbf{l},\nu',\mathbf{j},\nu} G\Gamma_{\rho,\mathbf{j}}^{\nu}
\nonumber \\
&& +\Gamma_{\delta,\mathbf{l}}G\tau_{\mathbf{i}}\gamma^{\mu} F_{\delta,\mathbf{l},\mathbf{j}}G\Gamma_{\delta,\mathbf{j}}+...\Big]\Big],
\nonumber \\
\Gamma_{\delta,\mathbf{i}} &=& -g_{\delta} \Big[\tau_{\mathbf{i}} + i\int\Big[\Gamma_{\sigma} G\tau_{\mathbf{i}}F_{\sigma}G\Gamma_{\sigma}
\nonumber\\
&& +\Gamma_{\omega}^{\nu'}G\tau_{\mathbf{i}} F_{\omega,\nu',\nu}G\Gamma_{\omega}^{\nu} \nonumber \\
&& +\Gamma_{\rho,\mathbf{l}}^{\nu'} G\tau_{\mathbf{i}}\gamma^{\mu} F_{\rho,\mathbf{l},\nu',\mathbf{j},\nu}G\Gamma_{\rho,\mathbf{j}}^{\nu}
\nonumber\\
&& +\Gamma_{\delta,\mathbf{l}}G\tau_{\mathbf{i}} F_{\delta,\mathbf{l},\mathbf{j}}G\Gamma_{\delta,\mathbf{j}} +...\Big]\Big].%\nonumber\\
\end{eqnarray}
These four integral equations are self-consistently coupled to the equation of $G(p)$ given by Eq.~(\ref{eq:dsegp}). Taking the $\sigma$ meson as an example, we illustrate the Feynman diagrams of the DS equation for $\Gamma_{\sigma}$ in Fig.\ref{fig:GammaDS}. The contributions from higher-order corrections are discarded. The diagrams for other DS equations have a similar structure and are not presented here.

Similar to the propagator, the vertex function is also an $8\times8$ matrix. Owing to the translational and rotational invariance of infinite nuclear matter, only the identity matrix and $\gamma^0$ contribute in the Dirac structure. In isospin space, isospin symmetry further restricts the structure to the identity matrix and $\tau_3$, so that other Pauli matrices drop out. As a result, the meson propagators and vertex functions admit simplified forms. We therefore redefine the vertex function by removing the Pauli matrices, gamma matrices, and bare vertices, retaining only the scalar renormalization part:
\begin{eqnarray}
\Gamma_{\sigma} &\to& \Gamma_{\sigma}(-g_{\sigma}),
\\
\Gamma_{\omega}^{\mu}	&\to&	\Gamma_{\omega}^{\mu}g_{\omega}\gamma^{\mu},
\\
\Gamma_{\rho,\mathbf{i}}^{\mu}&\to&\Gamma_{\rho,\mathbf{i}}^{\mu}\frac12g_{\rho}\tau_{\mathbf{i}}\gamma^{\mu},
\\
\Gamma_{\delta,\mathbf{i}}&\to&\Gamma_{\delta,\mathbf{i}}(-g_{\delta})\tau_{\mathbf{i}}.
\end{eqnarray}
As discussed above, symmetry constraints restrict the structure to the $\tau_3$ and $\gamma^0$ terms:
\begin{align}
F_{\omega,\mu,\nu}&\to F_{\omega,0,0},& F_{\rho,\mathbf{i},\mu,\mathbf{j},\nu}&\to F_{\rho,3,0,3,0},	\nonumber \\
F_{\delta,\mathbf{i},\mathbf{j}}&\to F_{\delta,3,3},&\Gamma_{\omega}^{\mu}&\to \Gamma_{\omega}^{0},\nonumber \\
\Gamma_{\rho,\mathbf{i}}^{\mu}&\to \Gamma_{\rho,3}^{0},	&\Gamma_{\delta,\mathbf{i}}&\to \Gamma_{\delta,3}.\nonumber
\end{align}
Since the indices of vertex functions and meson propagators have been fixed, we omit them in what follows. With this simplification, we find that $\Gamma_{\sigma}$ and $\Gamma_{\omega}$ have the same forms as $\Gamma_{\delta}$ and $\Gamma_{\rho}$, respectively. Consequently, the neutron and proton sectors decouple, allowing us to write the propagator and vertex functions in block-diagonal form:
\begin{eqnarray}
G &=& \begin{pmatrix}G_{\mathrm{p}}&0\\0&G_{\mathrm{n}}\end{pmatrix},
\\
\Gamma&=&\begin{pmatrix}\Gamma^{\mathrm{p}}&0\\0&\Gamma^{\mathrm{n}}\end{pmatrix}.
\end{eqnarray}
The neutron and proton components of the baryon propagator are each coupled to the corresponding components of the vertex functions and satisfy the same DS equation structure.

To apply the DS equation to handle cold nuclear matter at finite densities, we perform an analytic continuation from real energy to Matsubara imaginary frequency. The DS equation for the nucleon propagator \cite{Zhu24, Zhu26} has the following generic form
\begin{eqnarray}
G^{-1}(p) &=& G_0^{-1}(p) + \int_{q}\Big[g_{\sigma}^2 G(p+q)F_{\sigma}(q)\Gamma_{\sigma}(q,p) \nonumber\\
&& +g_{\omega}^2 \gamma^0 G(p+q)\gamma^0F_{\omega}(q)\Gamma_{\omega}(q,p)
\nonumber \\
&& +\frac{1}{4}g_{\rho}^2\gamma^0 G(p+q)\gamma^0 F_{\rho}(q)\Gamma_{\rho}(q,p) \nonumber\\
&& +g_{\delta}^2G(p+q)F_{\delta}(q)\Gamma_{\delta,\mathbf{j}}(q,p)
\Big].
\label{eq:DSE}
\end{eqnarray}
With the introduction of frequency and momentum cutoffs, the integral measure $\int_q$ now takes the form
\begin{eqnarray}
\int_q \equiv \int_{-\Lambda_{\Omega}}^{+\Lambda_{\Omega}}
\frac{dq_0}{2\pi}\int_{0}^{\Lambda_{\mathrm{k}}
} \frac{d^{3}\mathbf{q}}{(2\pi)^{3}}.
\end{eqnarray}
The free propagators for the four mesons appearing in the Eq.~(\ref{eq:DSE}) are given by
\begin{eqnarray}
F_{\sigma}(q) &=& \frac{1}{(iq_0)^2 - \mathbf{|q|}^2 - m_{\sigma}^2},\\
F_{\delta}(q) &=& \frac{1}{(iq_0)^2 - \mathbf{|q|}^2 - m_{\delta}^2},\\
F_{\omega}(q) &=& -\frac{1}{(iq_0)^2 - \mathbf{|q|}^2 - m_{\omega}^2},\\
F_{\rho}(q) &=& -\frac{1}{(iq_0)^2 - \mathbf{|q|}^2 - m_{\rho}^2}.
\end{eqnarray}
Using these propagators, the corresponding vertex functions satisfy the following integral equations:
\begin{eqnarray}
\Gamma_{\sigma}(q,p) &=& \Gamma_{\delta}(q,p)\nonumber\\
&=&1-\int_{v}\Big[\left(g_{\sigma}^2F_{\sigma}(v-p)+g_{\delta}^2F_{\delta}(v-p)\right) \nonumber \\
&&\times \Gamma_{\sigma}(p-v,v+q)G(v+q)G(v)\Gamma_{\sigma}(v-p,p)
\nonumber\\
&& +\Big[g_{\omega}^2F_{\omega}(v-p)+\frac{g_{\rho}^2}{4}F_{\rho}(v-p)\Big] \nonumber \\
&& \times\Gamma_{\omega}(p-v,v+q)G(v+q)G(v)\Gamma_{\omega}(v-p,p)
\Big],\nonumber \\
\Gamma_{\omega}(q,p) &=& \Gamma_{\rho}(q,p)\nonumber \\
&=&1-\int_{v}\Big[\left(g_{\sigma}^2F_{\sigma}(v-p)+g_{\delta}^2F_{\delta}(v-p)\right) \nonumber \\
&&\times \Gamma_{\sigma}(p-v,v+q)G(v+q)\gamma^0G(v)\gamma^0\Gamma_{\sigma}(v-p,p) \nonumber \\
&& +\Big[g_{\omega}^2F_{\omega}(v-p)+\frac{g_{\rho}^2}{4}F_{\rho}(v-p)\Big] \nonumber \\
&& \times \Gamma_{\omega}(p-v,v+q)\gamma^0G(v+q)\gamma^0G(v)\Gamma_{\omega}(v-p,p)\Big].\nonumber
\end{eqnarray}
The dressed nucleon propagator can be expressed in terms of the scalar renormalization functions $A_0, A_1,$ and $A_2$ as
\begin{eqnarray}
G(p) = \frac{1}{iA_0(p) p_0\gamma^0 - A_1(p) \bm{p}\cdot \bm{\gamma}-A_2(p) m_\mathrm{N}}.
\end{eqnarray}
The renormalization functions $A_{0,1,2}(p)$ depend only on the nucleon four-momentum $p\equiv (p_{0},\mathbf{p})$. In contrast, the vertex functions depend on two independent four-momenta, namely $q\equiv (q_{0},\mathbf{q})$ and $p$. Retaining their full frequency and momentum dependence would render the resulting DS equations formally intricate and computationally prohibitive. To facilitate numerical solution, we neglect the momentum dependence of the vertex functions while retaining their frequency dependence. Specifically, the nucleon momentum $\mathbf{p}$ entering the vertex functions is fixed at the nucleon Fermi momentum, such that $|\mathbf{p}|=|\mathbf{p}+\mathbf{q}|=k^{}_{\mathrm{F}}$. This simplification leads to a set of DS equations amenable to numerical solution. Since the self-consistent integral equations for all renormalization and vertex functions are algebraically cumbersome, their complete expressions are provided in Appendix~\ref{sec:dsederivation}.

Including the vertex corrections significantly increases the technical complexity associated with solving DS equations. This difficulty is certainly not exclusive to QHD models, but represents a generic challenge shared by all analogous non-perturbative investigations in condensed-matter physics \cite{Liu21} and particle physics \cite{Roberts94, Roberts00}. For the special case of weak electron-phonon interaction in metals, Migdal's theorem guarantees that vertex corrections can be safely neglected when the phonon Debye frequency is far smaller than the electron Fermi energy \cite{Migdal58, Eliashberg60, Colemanbook}. Nevertheless, Migdal's theorem is not established outside this specific setting. For the vast majority of fermion-boson interacting systems, no fundamental principle permits the simplistic omission of vertex corrections. As demonstrated in Ref.~\cite{Zhu23}, the vertex corrections to the nucleon-pion coupling turn out to be sizable. Given these considerations, there is no solid theoretical justification for discarding vertex corrections within the QHD model considered in this work.

Here, we directly solve the vertex-corrected DS equations for the renormalization functions $A_{0,1,2}(p)$ via the iteration scheme described in Ref.~\cite{Liu21}. The complete expressions of these equations are presented in Appendix \ref{sec:dsederivation}. Including vertex corrections significantly complicates the integral equations for $A_{0,1,2}(p)$ and consequently increases the computational cost. In a recent work~\cite{Huang25}, analogous self-consistent equations were solved to study superconductivity mediated by nematic quantum critical fluctuations. We adopt the parallel algorithm developed therein to compute $A_{0,1,2}(p)$.

After including quantum many-body effects, we substitute the numerical solutions of $A_{0,1,2}(p)$ into the original Lagrangian density, which then takes the following form
\begin{eqnarray}
\mathcal{L}_{R} &=&	\sum_{i=p,n}\bar{\psi}^i(i\bar{A}_0^ip_0\gamma^0-\bar{A}_1^i \bm{p}\cdot \bm{\gamma}-\bar{A}_2^i m_{i})\psi^i
\nonumber \\&&
+\frac{1}{2}\partial_{\mu}\sigma\partial^{\mu}\sigma-\frac{1}{2}m_{\sigma}^2\sigma^2
-\frac{1}{4}\omega_{\mu\nu}\omega^{\mu\nu}+\frac{1}{2}m_{\omega}^2\omega_{\mu}\omega^{\mu}
\nonumber\\
&& -\frac{1}{4}\bm{\rho}_{\mu\nu}\cdot\bm{\rho}^{\mu\nu} + \frac{1}{2}m_{\rho}^2\bm{\rho}_{\mu}\cdot\bm{\rho}^{\mu} \nonumber\\
&& +\frac{1}{2}\partial_{\mu}\bm{\delta}\cdot\partial^{\mu}\bm{\delta}
-\frac{1}{2}m_{\delta}^2\bm{\delta}^2 \nonumber\\
&& +g_{\sigma}\sigma\bar{\psi}\psi - g_{\omega}\omega_{\mu} \bar{\psi}\gamma^{\mu}\psi \nonumber\\
&& -\frac{1}{2}g_{\rho}\bm{\rho}_{\mu}\cdot \bar{\psi}\bm{\tau}\gamma^{\mu}\psi + g_{\delta}\bm{\delta}\cdot \bar{\psi}\bm{\tau}\psi.
\end{eqnarray}
Here, $\mathrm{i}$ stands for $\mathrm{p}$ or $\mathrm{n}$, representing the proton part and the neutron part, respectively. The symbol $\bar{A}_{0,1,2}^{\mathrm{i}}$ represents the renormalization factor averaged over the nucleon frequency, defined as follows
\begin{eqnarray}
\bar{A}_{0,1,2}^{\mathrm{i}}(|\mathbf{p}|) = \frac{\int dp_0 A_{0,1,2}^{\mathrm{i}}(p_0,|\mathbf{p}|)}{\int dp_0}.
\end{eqnarray}
In Ref.~\cite{Zhu24}, the energy-averaged quantities $\bar{A}_{0,1,2}$ were assumed to be momentum independent. Given that strong nucleon-meson couplings can excite a substantial fraction of nucleons outside the Fermi sphere, we explicitly retain their momentum dependence in our subsequent calculations.

Within the mean-field approximation, the meson fields are replaced by their expectation values:
\begin{eqnarray}
\sigma&\to&\langle\sigma\rangle=\frac{g_{\sigma}}{m_{\sigma}^2}\langle\bar{\psi}\psi\rangle=\frac{g_{\sigma}}{m_{\sigma}^2}(\rho_{\mathrm{Sp}}+\rho_{\mathrm{Sn}}), \\
\omega&\to&\langle\omega^{0}\rangle=\frac{g_{\omega}}{m_{\omega}^2}\langle\bar{\psi}\gamma^0\psi\rangle=\frac{g_{\omega}}{m_{\omega}^2}(\rho_{\mathrm{Bp}}+\rho_{\mathrm{Bn}}), \\
\bm{\rho}&\to&\langle\rho^{0}_{3} \rangle =\frac{g_{\rho}}{2m_{\rho}^2} \langle\bar{\psi}\tau_3 \gamma^0 \psi\rangle =\frac{g_{\rho}}{2m_{\rho}^2}(\rho_{\mathrm{Bp}}-\rho_{\mathrm{Bn}}), \\
\bm{\delta}&\to&\langle\delta_{3}\rangle=\frac{g_{\delta}}{m_{\delta}^2}\langle\bar{\psi}\tau_3\psi\rangle=\frac{g_{\delta}}{m_{\delta}^2}(\rho_{\mathrm{Sp}}-\rho_{\mathrm{Sn}}).
\end{eqnarray}
Here, the renormalized baryon densities for neutrons and protons are given by
\begin{equation}
\rho_{\mathrm{Bi}}^* = \frac{2}{\pi}\int_0^{k_{\mathrm{Fi}}}\frac{|\mathbf{p}|^2d|\mathbf{p}|}{2\pi}\frac{1}{\bar{A}_0^{\mathrm{i}}(|\mathbf{p}|)},
\end{equation}
where $k_{\mathrm{Fi}}$ denotes the Fermi momentum of the nucleon species $i$. The corresponding renormalized scalar densities read
\begin{equation}
\rho_{\mathrm{Si}}^* = \frac{2}{\pi}\int_0^{k_{\mathrm{Fi}}}\frac{|\mathbf{p}|^2d|\mathbf{p}|}{2\pi}\frac{m_{\mathrm{i}}^*(|\mathbf{p}|)/\bar{A}_0^{\mathrm{i}}(|\mathbf{p}|)}{E_{\mathrm{Fi}}^*(|\mathbf{p}|)}.
\end{equation}
In the above expressions, the energy spectra $E_{\mathrm{Fi}}^*(|\mathbf{p}|)$ are defined as
\begin{equation}
E_{\mathrm{Fi}}^*(|\mathbf{p}|) = \sqrt{\frac{(\bar{A}_1^\mathrm{i}(|\mathbf{p}|)|\mathbf{p}|)^2}{(\bar{A}_0^{\mathrm{i}}(|\mathbf{p}|))^2}+{m_{\mathrm{i}}^*}^2(|\mathbf{p}|)},
\end{equation}
where the momentum-dependent effective masses $m_{\mathrm{i}}^*(|\mathbf{p}|)$ are given by
\begin{eqnarray}
m_{\mathrm{i}}^*(|\mathbf{p}|)= \frac{\bar{A}_2^{\mathrm{i}}(|\mathbf{p}|)m_{\mathrm{i}} -\frac{g_{\sigma}^2}{m_{\sigma}^2}(\rho_{\mathrm{Sp}}^*+\rho_{\mathrm{Sn}}^*)+\frac{g_{\delta}^2}{m_{\delta}^2}(\rho_{\mathrm{Sp}}^*-\rho_{\mathrm{Sn}}^*)}{\bar{A}_0^{\mathrm{i}}(|\mathbf{p}|)}.\nonumber \\
\end{eqnarray}
Notably, the renormalization functions $\bar{A}_{0,1,2}^{\mathrm{i}}(|\mathbf{p}|)$ appear explicitly in these expressions. Retaining their momentum dependence allows for a more realistic description of quantum many-body effects.

In the rest frame of nuclear matter, the expectation value of the energy-momentum tensor is diagonal, i.e., $$\langle T^{\mu\nu} \rangle = \mathrm{diag}(\varepsilon, P, P, P).$$ The energy density $\varepsilon = \langle T^{00} \rangle$ and the pressure $P = \frac{1}{3}\langle T^{ii} \rangle$ of the nuclear matter, including the meson field contributions, read
\begin{eqnarray}
\varepsilon_{\mathrm{N}} &=& \sum_{i=p,n}\varepsilon_i + \frac{g_{\sigma}^2}{2m_{\sigma}^2}\rho_{\mathrm{S}}^{*2} + \frac{g_{\omega}^2}{2m_{\omega}^2}\rho_{\mathrm{B}}^{*2}
+ \frac{g_{\rho}^2}{8m_{\rho}^2}\rho_{3}^{*2} 
\nonumber\\&&
+ \frac{g_{\delta}^2}{2m_{\delta}^2}\rho_{\mathrm{S}3}^{*2}, \\
P_{\mathrm{N}} &=&\sum_{i=p,n} P_i  - \frac{g_{\sigma}^2}{2m_{\sigma}^2}\rho_{\mathrm{S}}^{*2} + \frac{g_{\omega}^2}{2m_{\omega}^2}\rho_{\mathrm{B}}^{*2} + \frac{g_{\rho}^2}{8m_{\rho}^2}\rho_{3}^{*2} 
\nonumber\\&&
- \frac{g_{\delta}^2}{2m_{\delta}^2}\rho_{\mathrm{S}3}^{*2},
\end{eqnarray}
where
\begin{eqnarray}
\varepsilon_i &=& \frac{2}{\pi}\int_0^{k_{\mathrm{Fi}}} \frac{|\mathbf{p}|^2d|\mathbf{p}|}{2\pi} E_{\mathrm{Fi}}^*(|\mathbf{p}|), \\
P_i &=& \frac{2}{3\pi}\int_0^{k_{\mathrm{Fi}}} \frac{|\mathbf{p}|^2 d|\mathbf{p}|}{2\pi} \frac{(\bar{A}_1^{\mathrm{i}}(|\mathbf{p}|)|\mathbf{p}|)^2}{(\bar{A}_{0}^{\mathrm{i}}(|\mathbf{k}|))^2 E_{\mathrm{Fi}}^*(|\mathbf{p}|)}.
\end{eqnarray}
Here we have introduced the total baryon density $\rho_{\mathrm{B}}^* = \rho_{\mathrm{Bp}}^* + \rho_{\mathrm{Bn}}^*$ and the total scalar density $\rho_{\mathrm{S}}^* = \rho_{\mathrm{Sp}}^* + \rho_{\mathrm{Sn}}^*$, as well as the isospin densities $\rho_{3}^* = \rho_{\mathrm{Bp}}^* - \rho_{\mathrm{Bn}}^*$ and $\rho_{\mathrm{S}3}^* = \rho_{\mathrm{Sp}}^* - \rho_{\mathrm{Sn}}^*$.

\begin{table*}[htbp]
\footnotesize
\renewcommand{\arraystretch}{1.5}
\caption{MCMC-fitted coupling parameters and comparison of the resulting nuclear-matter properties with reference values. The $\sigma\omega\rho$-v models are fitted within the DS-equation framework including vertex corrections, while the bare-vertex model $\sigma\omega\rho$-k2.0L5 is obtained by performing the same fitting procedure but with all vertex corrections neglected. The models are distinguished by the momentum cutoff $\Lambda_{\mathrm{k}}$ and the symmetry energy slope $L_s$.}
\centering
\setlength{\tabcolsep}{4pt}
\begin{tabular*}{\textwidth}{@{\extracolsep{\fill}}lcccccc@{}}
\toprule \hline\hline
 model & $\Lambda_{\mathrm{k}}/k_{\mathrm{F}}$ & $g_{\sigma}$ & $g_{\omega}$ & $g_{\rho}$ & $m_{\sigma}^*/m_{\sigma}$ & $a_{\rho}$\\
\midrule \hline
$\sigma\omega\rho$-vk2.75L5& 2.750 & 12.07 & 11.29 & 6.74 & 1.319 & 0.606 \\
$\sigma\omega\rho$-vk2.0L5& 2.037 & 13.16 & 11.43 & 6.96 & 1.435 & 0.570 \\
$\sigma\omega\rho$-k2.0L5& 2.037 & 13.16 & 11.40 & 6.99 & 1.439 & 0.565 \\
$\sigma\omega\rho$-vk2.0L2& 2.037 & 13.13 & 11.45 & 7.03 & 1.429 & 0.953\\
$\sigma\omega\rho$-vk1.7L2& 1.700 & 14.48 & 11.45 & 7.12 & 1.579 & 0.932\\
\addlinespace
\midrule
physical quantity & $\rho_{\mathrm{B}0}$ (fm$^{-3}$)& $m_{N}^*$ (MeV) & $E_\mathrm{b}$  (MeV)& $K$ (MeV) & $E_\mathrm{s}$(MeV) & $L_{\mathrm{s}}$(MeV)\\
\midrule \hline
$\sigma\omega\rho$-vk2.75L5& 0.16 & 603 & -16.0 & 242 & 31.0 & 50.0 \\
$\sigma\omega\rho$-vk2.0L5& 0.16 & 601 & -16.0 & 241 & 30.8 & 50.0 \\
$\sigma\omega\rho$-k2.0L5& 0.16 & 603 & -16.0 & 237 & 30.9 & 50.0 \\
$\sigma\omega\rho$-vk2.0L2& 0.16 & 600 & -15.7 & 244 & 31.1 & 20.0 \\
$\sigma\omega\rho$-vk1.7L2& 0.16 & 601 & -16.0 & 241 & 31.2 & 20.0 \\
reference range& $0.16\pm0.01$ & $620\pm94$ & $-16.0\pm1.0$ & $240\pm20$ & $31.0\pm3.0$ &  \\
\addlinespace
\bottomrule \hline\hline
\end{tabular*}
\label{tab:MCMC}
\end{table*}

In symmetric nuclear matter, in which the protons and neutrons have equal Fermi momenta ($k_{\mathrm{Fp}}=k_{\mathrm{Fn}}$), the distinction between nucleon species vanishes. Thus, the subscript $i$ is omitted in the following expressions. Using the thermodynamic relation
\begin{equation}
P_{\mathrm{N}} = \rho_{\mathrm{B}}^{*2} \frac{\partial(\varepsilon_{\mathrm{N}}/\rho_{\mathrm{B}}^*)}{\partial\rho_{\mathrm{B}}^*},
\end{equation}
we derive the observable quantities at saturation density, including the binding energy per nucleon $E_{\mathrm{b}}$, the effective nucleon mass $m_{\mathrm{N}}^*$, the compressible modulus $K$, the symmetry energy $E_{\mathrm{s}}$, and its slope $L_{\mathrm{s}}$:
\begin{eqnarray}
E_{\mathrm{b}} &=& \frac{\varepsilon_{\mathrm{N}}}{\rho_{\mathrm{B}}^*}-m_{\mathrm{N}}, \\
m_{\mathrm{N}}^* &=& m^*(|\mathbf{p}|=k_{\mathrm{F}}), \\
K &=& \frac{3\bar{A}_1^2k_{\mathrm{F}}^2}{\bar{A}_0E_\mathrm{F}^*}\Big|_{|\mathbf{p}|=k_{\mathrm{F}}}
+\frac{9g_{\omega}^2\rho_{\mathrm{B}}^*}{m_{\omega}^2}
\nonumber\\&&
-\Bigg\{\frac{9g_{\sigma}^2\frac{{m_{\mathrm{N}}^*}^2}{{E_{\mathrm{F}}^*}^2}\rho_{\mathrm{B}}^*}{{m_{\sigma}^*}^2+\frac{3g_{\sigma}^2}{\bar{A}_0}(\frac{\rho_{\mathrm{s}}^*}{m_{\mathrm{N}}^*}-\frac{g_{\delta}^2}{m_{\mathrm{N}}^*}-\frac{\rho_{\mathrm{B}}^*}{E_{\mathrm{F}}^*})}\Bigg\}\Big|_{|\mathbf{p}|=k_{\mathrm{F}}}, \\
E_{\mathrm{s}} &=& \frac{\bar{A}_1^2k_{\mathrm{F}}^2}{6\bar{A}_0E_{\mathrm{F}}^*}\Big|_{|\mathbf{p}|=k_{\mathrm{F}}}
+\frac{g_{\rho}^2\rho_{\mathrm{B}}^*}{8m_{\rho}^2}
\nonumber\\&&
-\Bigg\{\frac{g_{\delta}^2\frac{{m_{\mathrm{N}}^*}^2}{{E_{\mathrm{F}}^*}^2}\rho_{\mathrm{B}}^*}{{m_{\delta}^*}^2+\frac{3g_{\delta}^2}{\bar{A}_0}(\frac{\rho_{\mathrm{s}}^*}{m_{\mathrm{N}}^*}-\frac{g_{\delta}^2}{m_{\mathrm{N}}^*}-\frac{\rho_{\mathrm{B}}^*}{E_{\mathrm{F}}^*})}\Bigg\}\Big|_{|\mathbf{p}|=k_{\mathrm{F}}}.
\end{eqnarray}
With the definition $\Delta=\frac{3}{\bar{A}_0}(\frac{\rho_{\mathrm{S}}^*}{m_{\mathrm{N}}^*}-\frac{\rho_{\mathrm{B}}^*}{E_{\mathrm{F}}^*})|_{|\mathbf{p}|=k_{\mathrm{F}}}$, the symmetry energy slope is given by
\begin{eqnarray}
L_{\mathrm{s}} &=& \frac{\bar{A}_1^2k_{\mathrm{F}}^2}{3\bar{A}_0E_{\mathrm{F}}^*}\Big|_{|\mathbf{p}|=k_{\mathrm{F}}} + \frac{3g_{\rho}^2\rho_{\mathrm{B}}^*}{8m_{\rho}^2}
\nonumber\\&&
-\frac{\bar{A}_1^4k_{\mathrm{F}}^4}{6\bar{A}_0^3{E_{\mathrm{F}}^*}^3}\Bigg(1 -\frac{
\frac{2g_{\sigma}^2{m_{\mathrm{N}}^*}^2k_{\mathrm{F}}}{\pi^2\bar{A}_1^2E_{\mathrm{F}}^*}}{
{m_{\sigma}^*}^2+g_{\sigma}^2\Delta}\Bigg)\Big|_{|\mathbf{p}|=k_{\mathrm{F}}}
\nonumber\\
&& -\frac{\frac{g_{\delta}^2{m_{\mathrm{N}}^*}^2 \rho_{\mathrm{B}}^*}{2{E_{\mathrm{F}}^*}^2}}{m_{\delta}^2+g_{\delta}^2\Delta}\Bigg\{3-\frac{2\bar{A}_1^2k_{\mathrm{F}}^2}{\bar{A}_0^2{E_{\mathrm{F}}^*}^2} - \frac{\frac{6g_{\sigma}^2\rho_{\mathrm{B}}^*}{\bar{A}_0E_{\mathrm{F}}^*}(1-(\frac{m_{\mathrm{N}}^*}{E_{\mathrm{F}}^*})^2)}{{m_{\sigma}^*}^2+g_{\sigma}^2\Delta}
\nonumber\\
&& +\frac{3g_{\delta}^2\rho_{\mathrm{B}}^*}{{m_{\delta}^*}^2 + g_{\delta}^2\Delta} \Bigg[\frac{\frac{2g_{\sigma}^2\Delta}{\bar{A}_0E_{\mathrm{F}}^*}}{{m_{\sigma}^*}^2 + g_{\sigma}^2\Delta} \nonumber\\
&& -\frac{\bar{A}_1^2k_{\mathrm{F}}^2}{\bar{A}_0^3{E_{\mathrm{F}}^*}^3}\Bigg(1+\frac{\frac{3g_{\sigma}^2\rho_{\mathrm{B}}^*}{\bar{A}_0E_{\mathrm{F}}^*}}{{m_{\sigma}^*}^2+g_{\sigma}^2\Delta}\Bigg)\Bigg]\Bigg\}
\Big|_{|\mathbf{p}|=k_{\mathrm{F}}}.\label{eq:Ls}
\end{eqnarray}

For realistic NS matter, however, electrons and muons must be included to maintain charge neutrality. Assuming a gas of free leptons ($l=e,\mu$), their contributions to the energy density are
\begin{eqnarray}
\varepsilon_l &=& \frac{1}{8\pi^2}\left(k_{\mathrm{Fl}}\mu_l^3 + k_{\mathrm{Fl}}^3\mu_l - m_l^4\ln\frac{k_{\mathrm{Fl}}+\mu_l}{m_l}\right),
\end{eqnarray}
and the corresponding pressures satisfy
\begin{eqnarray}
P_l &=& \rho_l\mu_l - \varepsilon_l.
\end{eqnarray}
The total energy density and pressure of NS matter are thus
\begin{equation}
\varepsilon = \varepsilon_{\mathrm{N}} + \varepsilon_e + \varepsilon_{\mu}, \qquad P = P_{\mathrm{N}} + P_e + P_{\mu}.\label{eq:EOS}
\end{equation}
Here, $m_e$ and $m_{\mu}$ denote the masses of electrons and muons, respectively. Their chemical potentials and Fermi momenta are determined by the conditions of chemical equilibrium and charge conservation (see Appendix~\ref{sec:appeB} for details).

By solving the DS equations at various Fermi momenta (corresponding to different baryon densities) and integrating the resulting expressions, we obtain the EOS of NSs, Eq.~(\ref{eq:EOS}), which relates energy density and pressure. Using this EOS, macroscopic properties such as the mass-radius relation and the tidal deformability can be derived.

\section{Results and Discussions}
\label{sec:results}
In this section, we first present the fitted model parameters and the constructed unified EOS, and then calculate the macroscopic properties of NSs to confront them with the latest astrophysical observations.

\subsection{Equation of state and neutron star structure}
Although our starting point is a generic linear QHD model with four meson species, our calculations indicate that the $\delta$ meson plays a much less significant role than the other mesons~\cite{Zhu24}. To keep the model as simple as possible, we adopt a linear $\sigma$-$\omega$-$\rho$ model with six adjustable parameters: the momentum integration cutoff $\Lambda_{\mathrm{k}}$, the $\sigma$-meson coupling constant $g_{\sigma}$, the renormalized $\sigma$-meson mass $m^*_{\sigma}$, the $\omega$-meson coupling constant $g_{\omega}$, the $\rho$-meson coupling constant $g_{\rho}$, and a density-dependent modification factor $a_{\rho}$ (defined below). The model also includes several fixed parameters: the $\omega$-meson mass $m_{\omega}$, the $\rho$-meson mass $m_{\rho}$, and the upper limit of the imaginary frequency $\Lambda_\Omega = 1500\,\text{MeV}$. Since the summation over imaginary frequencies is free from ultraviolet divergence, $\Lambda_\Omega$ is chosen to exceed all other energy scales, and the final results are insensitive to its precise value.

We use the Markov chain Monte Carlo (MCMC) method~\cite{MCMC} to fit five saturation properties of symmetric nuclear matter: the saturation density $\rho_{\mathrm{B}0}$, the binding energy per nucleon $E_{\mathrm{b}}$, the effective nucleon mass $m_{\mathrm{N}}^{*}$, the compressible modulus $K$, and the symmetry energy $E_{\mathrm{s}}$, under the additional condition of zero pressure at saturation. The resulting parameter sets are referred to as the $\sigma\omega\rho$-v models. Because multiple parameter sets reproduce these observables with comparable accuracy, they are labeled according to the value of the momentum cutoff $\Lambda_{\mathrm{k}}$. Starting from each vertex-corrected fit, we perform the same fitting procedure with the vertex corrections neglected to obtain the corresponding bare-vertex model. For the comparison presented below, we focus on one representative case with $\Lambda_{\mathrm{k}}/k_{\mathrm{F}}=2.0$ (denoted k2.0) and $L_s\approx50$\,MeV, which is denoted $\sigma\omega\rho$-k2.0L5. The fitted parameters and the resulting saturation properties of all models are collected in Table~\ref{tab:MCMC}. We note that $g_{\sigma}$ decreases monotonically as $\Lambda_{\mathrm{k}}$ increases, and $m_{\sigma}^*$ shows the same tendency, so that the ratio $g_{\sigma}/m_{\sigma}^*$ remains nearly constant across the different parametrizations.

\begin{table}[htbp]
\footnotesize
\renewcommand{\arraystretch}{1.8}
\caption{Predicted maximum masses $M_{\mathrm{TOV}}$ and tidal deformabilities $\Lambda_{1.4}$ of the $1.4\,M_\odot$ NS for the five model parametrizations considered in this work. }
\centering
\setlength{\tabcolsep}{4pt}
\begin{tabular*}{\columnwidth}{@{\extracolsep{\fill}}lcc@{}}
\toprule \hline\hline
model  & $M_{\mathrm{TOV}}/M_{\odot}$ & $\Lambda_{1.4}$ \\
\midrule \hline
$\sigma\omega\rho$-vk2.75L5  & 2.573 & 886 \\
\addlinespace
$\sigma\omega\rho$-k2.0L5 & 2.607 & 760 \\
\addlinespace
$\sigma\omega\rho$-vk2.0L5  & 2.599 & 780 \\
\addlinespace
$\sigma\omega\rho$-vk2.0L2  & 2.442 & 446 \\
\addlinespace
$\sigma\omega\rho$-vk1.7L2  & 2.370 & 360 \\
\addlinespace
\bottomrule \hline\hline
\end{tabular*}
\label{tab:arho}
\end{table}

The symmetry energy slope $L_s$ shown in Eq.~(\ref{eq:Ls}) is not yet tightly constrained, and recent analyses based on the PREX-II~\cite{PREX2021} and CREX~\cite{CREX2022} neutron skin data yield significantly discrepant constraints on $L_s$. Specifically, by identifying nuclear interactions that optimally satisfy both measurements, Ref.~\cite{Lattimer23} derived $L_s = 53 \pm 13\,\text{MeV}$, which agrees well with constraints from neutron matter theory and measurements of nuclear mass and dipole polarizability. In contrast, a Bayesian inference based on the Skyrme energy density functional~\cite{Chen23}, where the combined fit is strongly weighted by the higher precision of the CREX data, suggests a much softer symmetry energy with a central value of $L \approx 17\,\text{MeV}$. However, it is found that a density-independent $g_{\rho}$ in our model substantially overestimates $L_s$, with the predicted value lying well above the upper limit of the constraint from Ref.~\cite{Lattimer23}. To remedy this discrepancy, we introduce a density dependence for $g_{\rho}$ with respect to the baryon density $\rho_{\mathrm{B}}$. Following Refs.~\cite{TW99, Shen21}, we make the following replacement:
\begin{eqnarray}
g_{\rho}\to \xi_{\rho}(\rho^*_{\mathrm{B}})=g_{\rho}\exp \left\{-a_{\rho}\left(\frac{\rho^*_{\mathrm{B}}}{\rho_{\mathrm{B}0}} - 1\right)\right\},\label{eq:arho}
\end{eqnarray}
where $\rho_{\mathrm{B}0} \approx 0.16\,\mathrm{fm}^{-3}$ and $a_{\rho}$ is an independent tuning parameter. This density-dependent modification alters both the pressure and the symmetry energy slope, yielding the following corrections:
\begin{eqnarray}
\delta P &=& -\frac{\xi_{\rho}^2\rho_3^{*2}\rho_{\mathrm{B}}^*}{4m_{\rho}^2\rho_{\mathrm{B}0}}a_{\rho},
\\
\delta L_s &=&- \frac{3\xi_{\rho}^2\rho_{\mathrm{B}}^{*2}}{4m_{\rho}^2\rho_{\mathrm{B0}}} a_{\rho}.
\end{eqnarray}

\begin{figure}[htbp]
%\centering
\includegraphics[width=0.9\linewidth]{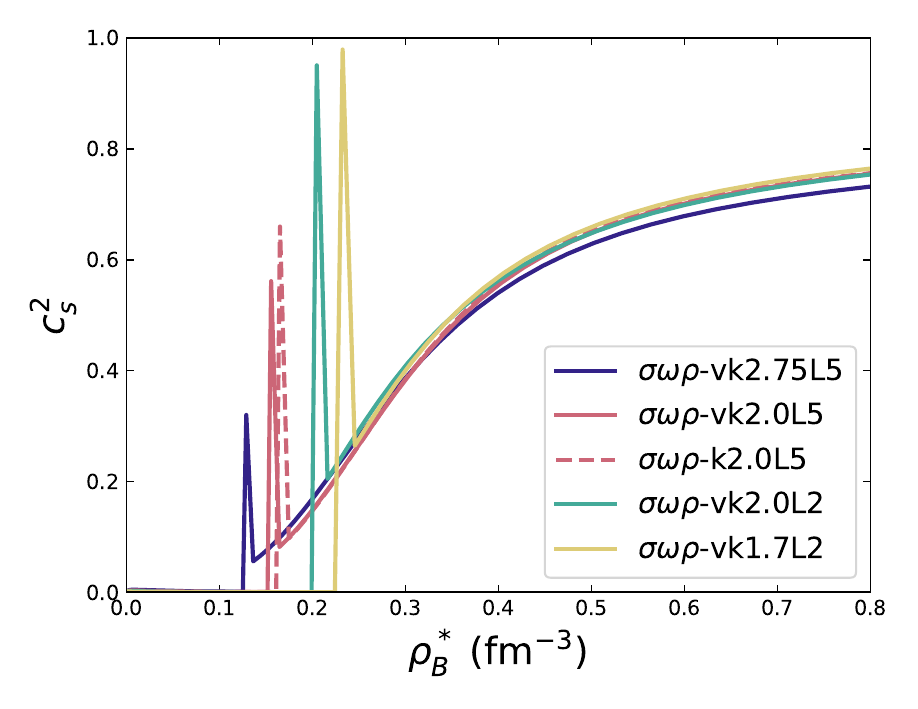}
\caption{The dependence of the square of sound velocity on density obtained from each model. The small non-monotonic feature visible at low density originates from the crust-core matching: because the core EOS is rather stiff at high densities, the low-density crust EOS supplied by the \texttt{CUTER v2}~\cite{Davis24, Davis25} reconstruction is comparatively soft, giving rise to a localized bump of $c_s^2$ in the matching region. In all cases $c_s^2$ remains below the causal limit $c_s^2<1$ throughout, so causality is never violated.} \label{fig:SS}
\end{figure}.

To explore the parameter space favored by the distinct constraints discussed above, we tune the density-dependent parameter $a_{\rho}$ to generate two classes of symmetry energy slopes: a stiffer value $L_s \approx 50\,\text{MeV}$ (denoted as ${\rm L}5$), which aligns with the constraint in Ref.~\cite{Lattimer23}, and a softer value $L_s\approx20\,\text{MeV}$ (denoted as ${\rm L}2$), which covers the regime suggested by Ref.~\cite{Chen23}. Specifically, the ${\rm L}2$ models are obtained by adopting a larger $a_{\rho} \approx 0.95$ to reduce the slope, while the ${\rm L}5$ models use $a_{\rho} \approx (0.56$--$0.61)$ to retain the stiffer value. Based on this setup, we construct five representative models (Table~\ref{tab:MCMC}): the bare-vertex reference model $\sigma\omega\rho$-k2.0L5 and four vertex-corrected models ($\sigma\omega\rho$-vk2.0L5, $\sigma\omega\rho$-vk2.0L2, $\sigma\omega\rho$-vk2.75L5, and $\sigma\omega\rho$-vk1.7L2). For these models, we solve the TOV equation~\cite{Tolman34, Oppenheimer39} with the unified crust-core EOS~\cite{Davis24,Davis25} and collect the resulting maximum masses $M_{\mathrm{TOV}}$ and tidal deformabilities $\Lambda_{1.4}$ in Table~\ref{tab:arho}. All five models support maximum masses in the range $M_{\mathrm{TOV}} \approx (2.37$--$2.61)\,M_\odot$, comfortably exceeding the $2\,M_\odot$ limit established by the observed massive pulsars PSR J1614-2230~\cite{Demorest10}, PSR J0348-0432~\cite{Antoniadis13}, PSR J0740-6620~\cite{Cromartie19} and PSR J0952-0607~\cite{Romani22}, with the softer $L_s \approx 20\,\text{MeV}$ models yielding the smallest maximum masses.

We employ the \texttt{CUTER v2} code~\cite{Davis24,Davis25} to construct the unified EOS by self-consistently reconstructing the low-density crust EOS and smoothly matching it to the high-density core EOS, ensuring thermodynamic consistency and a causal crust-core transition. Unlike the previous work in Ref.~\cite{Zhu24}, which lacked such a matching, this treatment is essential because the radii and tidal deformabilities of low- and intermediate-mass NSs are highly sensitive to the low-density EOS. As we will show below, implementing this realistic matching on top of our DS treatment markedly improves the agreement with both the GW170817 tidal-deformability constraints and the NICER mass-radius constraints. Together with the many-body quantum effects described in Sec.~\ref{sec:dse}, this improved crust-core connection renders our results consistent with astrophysical observations.

For a stable and causal EOS, the sound speed must satisfy $c_s \leq 1$ (i.e., $c_s^2 \leq 1$). In Fig.~\ref{fig:SS} we plot the squared sound velocity $c_s^2$ as a function of the baryon density $\rho_{\mathrm{B}}^*$ for all five models. In each case $c_s^2$ increases with density and remains well below the causal limit $c_s^2=1$ over the whole density range considered. This confirms that our unified EOSs are causally consistent throughout the star. The differences among the five models are modest in the low- and intermediate-density region and become more visible at high density. In this regime the symmetry energy slope $L_s$ plays only a minor role; instead, the high-density sound speed is predominantly controlled by the momentum cutoff $\Lambda_{\mathrm{k}}$: the smallest-cutoff model $\sigma\omega\rho$-vk1.7L2 attains the largest $c_s^2$ at high density, whereas the largest-cutoff model $\sigma\omega\rho$-vk2.75L5 gives the smallest one.  The small non-monotonic bump of $c_s^2$ visible at low density originates from the crust-core matching and does not affect these conclusions.

\subsection{Comparison with astrophysical observations}

In the past decade, the first detection of gravitational waves from a binary NS merger, GW170817, by the LIGO Scientific and Virgo Collaborations \cite{Abbott17, Abbott18} has provided stringent constraints on the tidal deformability of NSs, tightly linking the macroscopic stellar structure to the microscopic dense matter EOS. Concurrently, the NICER has enabled progressively more accurate measurements of the $M$-$R$ relations\cite{Riley19, Miller19, Vinciguerra24, Kini26, Riley21, Miller21, Salmi24, Dittmann24, Choudhury24, Miller26, Mauviard26, Mauviard25, Salmi24_J1231, Qi25, Gonzalez-Caniulef26}. These constraints are derived through consistent pulse profile modeling of X-ray data, which tightly constrains the stellar compactness by accounting for relativistic light bending, Doppler boosting, and the oblate shape of the rapidly rotating NSs. While early NICER results focused on PSR J0030+0451~\cite{Riley19, Miller19, Vinciguerra24, Kini26} and PSR J0740+6620~\cite{Riley21, Miller21, Salmi24, Dittmann24}, more recent observations of pulsars such as PSR J1614-2230~\cite{Mauviard26} and PSR J0437-4715~\cite{Choudhury24, Miller26} have expanded our observational window across a wider mass range. Intriguingly, the measurement of PSR J1614-2230~\cite{Mauviard26} reveals a relatively large mass ($\approx1.94\,M_\odot$) but a remarkably small radius ($\approx10.1\,\mathrm{km}$), which stands in stark contrast to the larger radius inferred for PSR J0740+6620~\cite{Riley21, Miller21, Salmi24, Dittmann24} with a similar mass. Furthermore, for the $\approx 1.4\,M_\odot$ regime, the inferred radii from PSR J0030+0451~\cite{Riley19, Miller19, Vinciguerra24, Kini26}, PSR J0437-4715~\cite{Choudhury24, Miller26}, and PSR J0614-3329~\cite{Mauviard25} exhibit notable discrepancies. It is highly challenging for one single NS EOS to pass through all these contours, sparking intense theoretical discussions regarding ``twin star'' configurations~\cite{Li25, Pal25}, self-bound hybrid stars~\cite{Zhang26}, or the existence of exotic matter (e.g., dark matter)~\cite{Hu26}.

\begin{figure}[htbp]
%\centering
\includegraphics[width=1.0\linewidth]{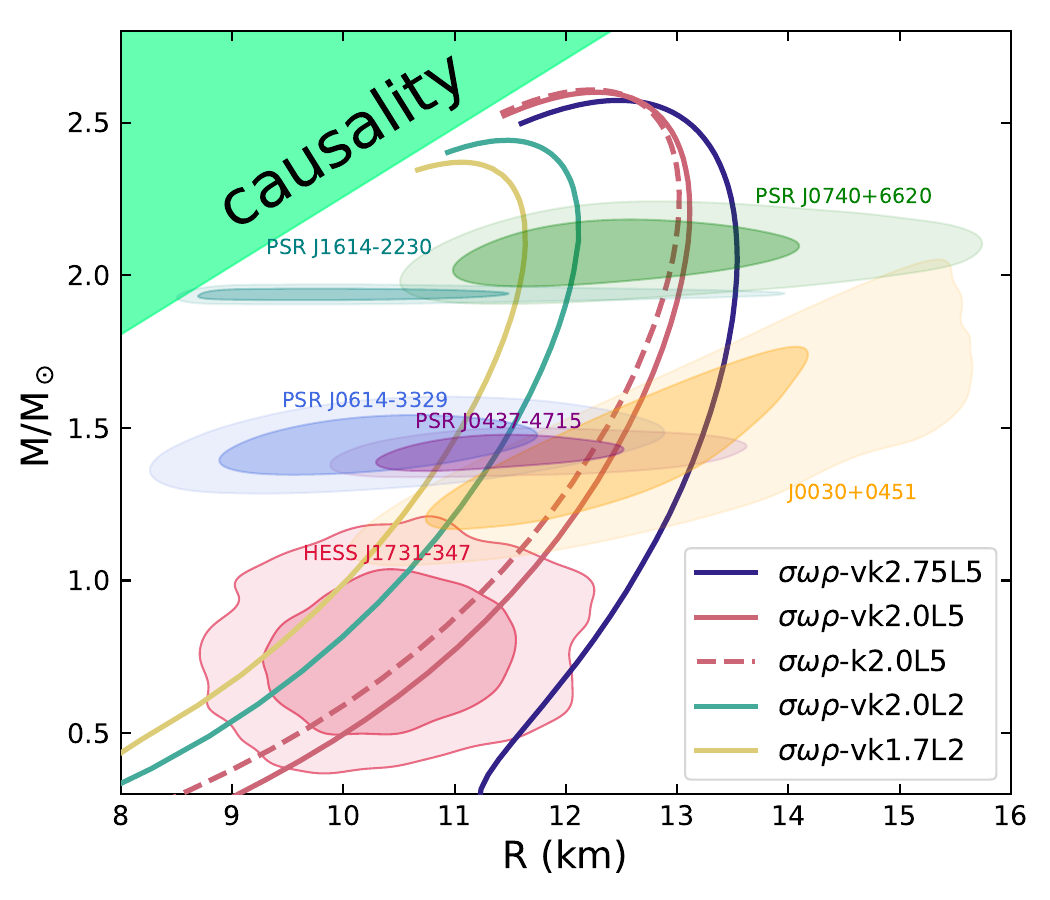}
\caption{Comparison between theoretical results of $M$-$R$ relations obtained from five models and recent astrophysical observations of compact stars. The filled contours denote the credible regions of the observed sources. For each source, the darker inner region corresponds to the 68.3$\%$ credible interval (1$\sigma$), while the lighter outer envelope, encompassing the darker one, represents the 95.4$\%$ credible interval (2$\sigma$). The observational constraints include five millisecond pulsars derived from NICER pulse profile modeling (PSR J0030+0451, PSR J0740+6620, PSR J1614-2230, PSR J0437-4715, and PSR J0614-3329), and the central compact object HESS J1731-347 derived from X-ray spectral fitting.} \label{fig:mr}
\end{figure}

To confront our theoretical models with these recent astrophysical observations, here we select a representative sample of five primary NICER targets with relatively tight constraints: PSR J0030+0451 \cite{Kini26}, PSR J0740+6620 \cite{Salmi24}, PSR J1614-2230 \cite{Mauviard26}, PSR J0437-4715 \cite{Choudhury24}, and PSR J0614-3329 \cite{Mauviard25}. For PSR J0437-4715, although a more recent analysis incorporating a modulated non-thermal component by Miller et al. \cite{Miller26} yields a broader radius posterior, we adopt the tighter constraint from Choudhury et al. \cite{Choudhury24} to ensure a more stringent EOS comparison. We do not include the recently reported NICER sources PSR J1231-1411 \cite{Salmi24_J1231, Qi25} and PSR J2124-3358 \cite{Gonzalez-Caniulef26} in our comparison, as their current $M$-$R$ posteriors remain relatively broad and highly model-dependent, thereby providing limited independent constraining power for the EOS. To further probe the low-mass regime of the EOS, we also include the central compact object HESS J1731-347 \cite{Doroshenko22}. Unlike NICER pulsars, its $M$-$R$ contour is derived from X-ray spectral fitting of its thermal emission. This object provides a unique low-mass anchor with $M = 0.77_{-0.17}^{+0.20}\,M_\odot$ and $R = 10.4_{-0.78}^{+0.86}\,\mathrm{km}$, which is crucial for mapping the EOS at lower densities.

The symmetry energy slope $L_s$ governs the isovector stiffness of the EOS and therefore directly shapes the NS structure: for a given NS mass, a larger $L_s$ increases the pressure in neutron-rich matter and drives the star to a larger radius, with the effect being most pronounced in the low- and intermediate-mass region. The two classes of symmetry energy slopes ($L_s\approx50$\,MeV and $L_s\approx20$\,MeV) constructed above therefore allow us to probe how the NS structure responds to the isovector part of the interaction. We find a systematic pattern: because $g_{\sigma}$, $m_{\sigma}^*$ and hence the high-density repulsion vary with the momentum cutoff $\Lambda_{\mathrm{k}}$ (Table~\ref{tab:MCMC}), a larger cutoff yields a larger $L_s$, and in turn the $M$-$R$ curves move to larger radii in the low- and intermediate-mass region. This is visible in Fig.~\ref{fig:mr}, where the five models are ordered by the low-mass radius as $\sigma\omega\rho$-vk1.7L2 $<$ vk2.0L2 $<$ k2.0L5 $\lesssim$ vk2.0L5 $<$ vk2.75L5.

The five $M$-$R$ curves in Fig.~\ref{fig:mr} correspond to the five models of Table~\ref{tab:arho}, which share identical saturation properties but differ in $L_s$ (and thus in the low-mass radius). The stiffest model, $\sigma\omega\rho$-vk2.75L5 ($L_s\approx50$\,MeV, largest cutoff), reproduces within $1\sigma$ the mass-radius constraints of only PSR J0740+6620 and PSR J0030+0451; its curve lies too far to the right (too large radii) for the remaining sources. Reducing the cutoff to $\Lambda_{\mathrm{k}}/k_{\mathrm{F}}=2.0$ moves the curve leftward, so that $\sigma\omega\rho$-vk2.0L5 passes through the $1\sigma$ regions of three pulsars and of the low-mass object HESS J1731-347 at the same time. Softening the symmetry energy further to $L_s\approx20$\,MeV ($\sigma\omega\rho$-vk2.0L2) shifts the low-mass branch to even smaller radii, and the curve then crosses the $1\sigma$ regions of four pulsars and of HESS J1731-347 simultaneously.

The recently observed massive and compact pulsar PSR J1614-2230, which sits at the upper-left corner of $M$-$R$ plane, is the most difficult source to reproduce: even the softest model we consider ($\sigma\omega\rho$-vk1.7L2, $L_s\approx20$\,MeV and the smallest cutoff $\Lambda_{\mathrm{k}}/k_{\mathrm{F}}=1.7$) only reaches the $2\sigma$ contour of this source. In principle one could lower the cutoff further to reduce the radius even more, but we find that doing so makes the core EOS so stiff that the low-density crust EOS supplied at the crust-core matching becomes inconsistent and turns superluminal. We therefore regard $L_s\approx20$\,MeV and $\Lambda_{\mathrm{k}}/k_{\mathrm{F}}=1.7$ as the practical lower end of our model family that keeps the whole unified EOS causal.

These results exhibit two complementary trends. On the one hand, a smaller $L_s$ softens the EOS and systematically reduces the radius of low- and intermediate-mass NSs, in line with the widely recognized positive correlation between $L_s$ and the NS radius~\cite{Shen21}. On the other hand, for a fixed $L_s$, a larger momentum cutoff $\Lambda_{\mathrm{k}}$ increases the radius. Physically, a larger cutoff allows nucleons to scatter to states farther away from the Fermi surface, which augments the repulsive many-body effects and thereby pushes the $M$-$R$ curves toward larger radii; the cutoff is therefore positively correlated with the low-mass radius, consistent with Fig.~\ref{fig:mr}. The interplay of these two mechanisms, together with the constraints from the massive pulsar PSR J1614-2230 and the small-radius anchor HESS J1731-347, collectively favors a soft symmetry energy ($L_s\approx20$\,MeV) and a moderate cutoff. In particular, the constraint from HESS J1731-347 acts as an effective low-mass selector among our models: the curves of the softer models pass through its $1\sigma$ region, whereas the stiffest model ($\sigma\omega\rho$-vk2.75L5) predicts a noticeably larger radius at this low mass and is thus disfavored.

\begin{figure}[htbp]
%\centering
\includegraphics[width=1.0\linewidth]{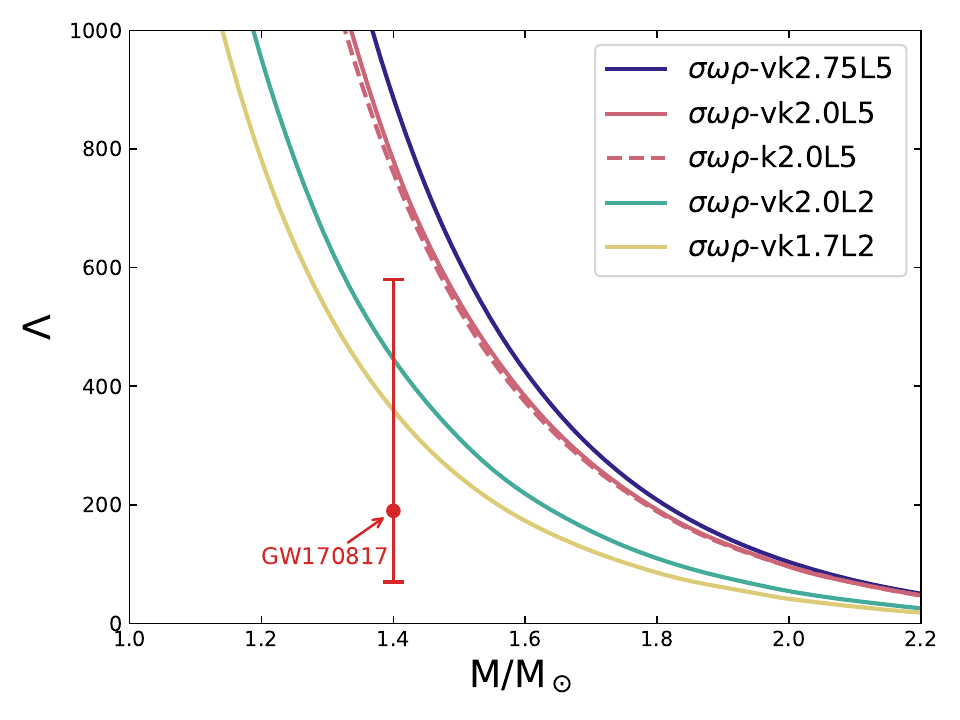}
\caption{The relationship between tidal deformability and NS mass obtained from five different models.} \label{fig:tidal}
\end{figure}

The tidal deformability exhibits the same ordering as the $M$-$R$ relation (Fig.~\ref{fig:tidal}): smaller $L_s$ and, for fixed $L_s$, smaller momentum cutoff both yield a softer EOS and therefore a smaller $\Lambda_{1.4}$. We compute the tidal deformability within the standard framework of~\cite{Hinderer08, Postnikov10}. Concretely, the two ${\rm L}2$ models, $\sigma\omega\rho$-vk2.0L2 and $\sigma\omega\rho$-vk1.7L2, predict $\Lambda_{1.4}\approx446$ and $360$, respectively, which lie well inside the GW170817 range $\Lambda_{1.4}=190^{+390}_{-120}$. The three ${\rm L}5$ models instead give noticeably larger values $\Lambda_{1.4}\approx(760$--$886)$, which exceed the upper bound of this range. This tightened consistency with GW170817 further supports the soft symmetry energy ($L_s\approx20$\,MeV) favored by the $M$-$R$ analysis, and shows that the medium- to high-density behavior implied by our many-body EOS is compatible with the gravitational-wave data once the low-density part is correctly matched to the crust.

Before closing this section, we return to the role of the vertex corrections on the final observables. Comparing the vertex-corrected model $\sigma\omega\rho$-vk2.0L5 with its bare-vertex counterpart $\sigma\omega\rho$-k2.0L5, we find from Figs.~\ref{fig:mr} and~\ref{fig:tidal} that the vertex corrections, on the whole, shift the $M$-$R$ curve to slightly larger radii in the low- and intermediate-mass region, while leaving the maximum mass essentially unchanged; their effect on the tidal deformability $\Lambda_{1.4}$ is almost negligible.

\begin{figure*}[htbp]
%\centering
\includegraphics[width=0.9\linewidth]{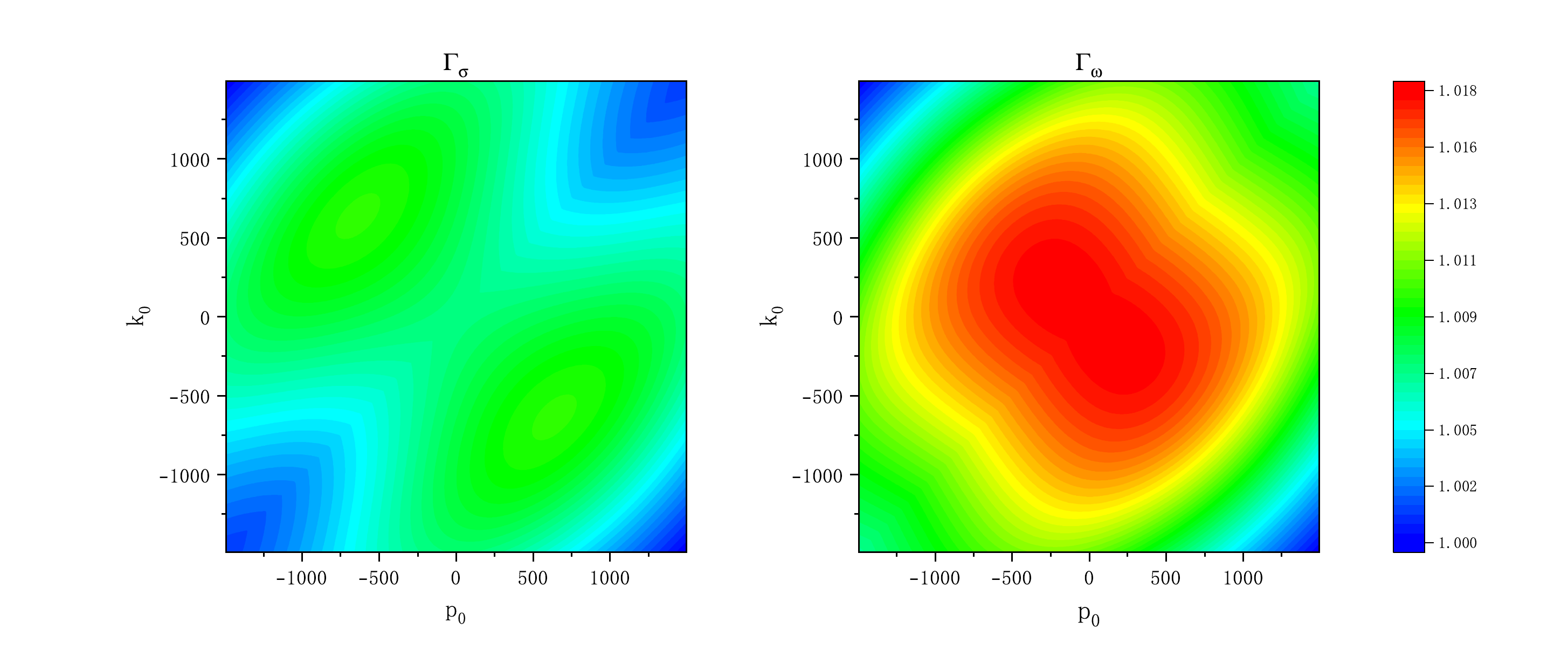}
\caption{Two-dimensional distribution of $\Gamma_\sigma$ and $\Gamma_\omega$ near the nuclear saturation density from the $\sigma\omega\rho$-vk2.0L5 model.} \label{fig:Gamma2D}
\end{figure*}

The microscopic origin of this behavior is revealed in Fig.~\ref{fig:Gamma2D}, where we display the fully dressed, frequency- and momentum-dependent vertex functions $\Gamma_\omega$ and $\Gamma_\sigma$ near the nuclear saturation density for the $\sigma\omega\rho$-vk2.0L5 model. Recall that in the bare-vertex approximation both vertices are simply unity. The figure shows that $\Gamma_\omega$ and $\Gamma_\sigma$ deviate only mildly from unity over the frequency-momentum range probed by the DS equations, and their dependence on $p_0$ and $|\mathbf{p}|$ is rather weak. This is true even though the corresponding bare couplings are large ($g_\sigma\simeq 13.16$ and $g_\omega\simeq 11.43$). The vertex corrections to nucleon-meson couplings thus remain comparatively small in the density region relevant for NS matter, for both the scalar ($\sigma$) and the vector ($\omega$) channels. The modification of the nucleon self-energies induced by these vertices is then further absorbed by the refitting of model parameters to the saturation properties (Table~\ref{tab:MCMC}), so that the net effect on the NS observables is quantitatively moderate, as observed above.

\section{Summary}\label{sec:summary}
In summary, we have explored quantum many-body effects in cold dense matter within an improved nonperturbative DS equation framework that incorporates the momentum dependence of three nucleon renormalization functions $A_{0,1,2}(p)$ and the lowest-order vertex corrections to nucleon--meson couplings. The zero-temperature EOS is constructed from the self-consistent solutions of these functions, and a smooth core-crust matching is implemented to ensure thermodynamic stability and causality of NS matter. Our theoretical results for the speed of sound, maximum NS mass, $M$-$R$ relations, and tidal deformability are well consistent with astrophysical constraints. Notably, the NS EOS determined with these many-body effects can simultaneously accommodate a large maximum NS mass and sufficiently small radii for low-mass NSs. This demonstrates that quantum many-body effects are essential for a consistent theoretical description of nuclear dense matter.

Our numerical calculations indicate that retaining the momentum dependence of $A_{0,1,2}(p)$ yields relatively mild modifications to macroscopic observables, whereas vertex corrections exert considerably stronger quantitative influences on the nucleon self-energies. Nevertheless, even calculations performed without vertex corrections produce EOS and NS observables broadly comparable to those obtained in the full calculation. This arises because the adjustable model parameters are calibrated to reproduce empirical saturation properties, effectively absorbing partial physical effects originating from both the momentum dependence and the vertex corrections. Although keeping the full momentum dependence and explicit vertex corrections improves the theoretical rigor, it drastically increases the computational cost of solving the coupled self-consistent DS equations. Moreover, the moderate improvement brought by these sophisticated ingredients is largely masked by the substantial uncertainties inherent in current astronomical observations.

For practical applications of the DS equation method to NS physics, it is computationally more economical to retain only the energy dependence of renormalization functions while omitting vertex corrections. Such a technical simplification preserves reasonable physical fidelity and substantially enhances computational efficiency. Even so, one should keep in mind that this is merely a working practical simplification rather than a fundamental theoretical truncation. The possible errors introduced by this approximation should be borne in mind when interpreting theoretical predictions.

Within the standard RMFT framework, the maximum mass of hyperon stars has been widely discussed to be generally around or below $2.2\,M_{\odot}$~\cite{Li18, Ma26}, primarily because the emergence of hyperon degrees of freedom tends to soften the high-density EOS under the mean-field approximation. However, by incorporating quantum many-body effects beyond this approximation, the resulting EOS can remain sufficiently stiff at high densities~\cite{Zhu26}, potentially supporting hyperon stars with maximum masses up to $2.60\,M_{\odot}$. Meanwhile, the same EOS remains soft enough at low densities to reproduce the $M$-$R$ relations and tidal deformabilities of $1.4\,M_{\odot}$ NSs in good agreement with astrophysical observations. While the inclusion of momentum-dependent renormalization functions and vertex corrections can quantitatively modify the EOS and related observables, the associated uncertainties are notably smaller than the qualitative differences arising from entirely omitting quantum many-body effects.

Beyond these microscopic ingredients, suitable smooth matching between the core EOS and the crust EOS is also required. This ensures that the unified EOS stays sufficiently soft at low densities. The central lesson drawn from the present work is that accounting for nuclear many-body effects together with proper core-crust matching is indispensable for an improved theoretical description of realistic NS matter.

The non-perturbative studies of NS matter presented in this paper can be further generalized to examine the impact of magnetic field and spin on the NS EOS and $M$-$R$ relations~\cite{Bocquet95}, the role of superfluidity in the NS interior~\cite{Sedrakian, Page}, as well as finite-temperature many-body effects~\cite{Jacobsen26}. Another future work is to apply the DS equation framework to explore the quantum many-body effects within quark mean-field models~\cite{Toki98, Liang2018, Shen24, Li20}. Furthermore, the same framework could be used to study the possible quark-matter cores of NSs~\cite{Annala20, Annala23, Xia22, Xia22b, Ju26}.

\section{Acknowledgement}

We acknowledge the support by the National Natural Science Foundation of China under grants 12073026 and 12433002, the Anhui Natural Science Foundation under grant 2208085MA11, the Young Scientists Fund (Category C) of the National Natural Science Foundation of China under grant 12605240 and the China Postdoctoral Science Foundation under grant 2025M783436. The numerical calculations in this paper have been done on the supercomputing system in the Supercomputing Center of University of Science and Technology of China.

\appendix

\section{Dyson-Schwinger equations of renormalization functions and vertex functions \label{sec:dsederivation}}

In this appendix, we provide the complete expressions for the self-consistent integral equations of the renormalization and vertex functions used in the main text.

To make the formula concise, we combine the renormalization functions with the physical quantities, still denoting them as $A_0$, $A_1$, and $A_2$: 
\begin{eqnarray}
A_0 p_0 \to A_0, \quad A_1|\mathbf{p}| \to A_1, \quad A_2m_{\mathrm{N}} \to A_2.
\end{eqnarray}
This notation is used only in certain formulas within the Appendix~\ref{sec:dsederivation}. Since the renormalization functions of protons and neutrons satisfy the same equation, the labels $\mathrm{p}$ and $\mathrm{n}$ are omitted.

\begin{widetext}
The self-consistent integral equations for the renormalization functions are
\begin{eqnarray}
A_0(p_0,|\mathbf{p}|) &=& p_0 + \int_0^{+\Lambda_{\Omega}} \frac{dk_0}{2\pi}\int_0^{+\Lambda_{\mathrm{k}}}\frac{d|\mathbf{k}|}{2\pi}|\mathbf{k}|^2\frac{A_0(k_0,|\mathbf{k}|)}{(A_0(k_0,|\mathbf{k}|))^2+(A_1(k_0,|\mathbf{k}|))^2+(A_2(k_0,|\mathbf{k}|))^2} \nonumber \\
&&\times \Big[\Gamma_{\sigma}(k_0,p_0)f_1(k_0,p_0,|\mathbf{k}|,|\mathbf{p}|)
-\Gamma_{\sigma}(-k_0,p_0)f_2(k_0,p_0,|\mathbf{k}|,|\mathbf{p}|)
\nonumber\\
&& -\Gamma_{\omega}(k_0,p_0)f_3(k_0,p_0,|\mathbf{k}|,|\mathbf{p}|)
+\Gamma_{\omega}(-k_0,p_0)f_4(k_0,p_0,|\mathbf{k}|,|\mathbf{p}|)
\Big], \\
A_1(p_0,|\mathbf{p}|) &=& p +\int_0^{+\Lambda_{\Omega}}\frac{dk_0}{2\pi} \int_0^{+\Lambda_{\mathrm{k}}}\frac{d|\mathbf{k}|}{2\pi}|\mathbf{k}|^2\frac{A_1(k_0,|\mathbf{k}|)}{(A_0(k_0,|\mathbf{k}|))^2+(A_1(k_0,|\mathbf{k}|))^2+(A_2(k_0,|\mathbf{k}|))^2} \nonumber \\
&&\times \Big[\Gamma_{\sigma}(k_0,p_0) f_5(k_0,p_0,|\mathbf{k}|,|\mathbf{p}|)
+ \Gamma_{\sigma}(-k_0,p_0)f_6(k_0,p_0,|\mathbf{k}|,|\mathbf{p}|)
\nonumber \\
&& +\Gamma_{\omega}(k_0,p_0)f_7(k_0,p_0,|\mathbf{k}|,|\mathbf{p}|)
+\Gamma_{\omega}(-k_0,p_0)f_8(k_0,p_0,|\mathbf{k}|,|\mathbf{p}|)
\Big], \\
A_2(p_0,|\mathbf{p}|) &=& m_N -\int_0^{+\Lambda_{\Omega}} \frac{dk_0}{2\pi}\int_0^{+\Lambda_{\mathrm{k}}}\frac{d|\mathbf{k}|}{2\pi}|\mathbf{k}|^2\frac{A_2(k_0,|\mathbf{k}|)}{(A_0(k_0,|\mathbf{k}|))^2 + (A_1(k_0,|\mathbf{k}|))^2+(A_2(k_0,|\mathbf{k}|))^2} \nonumber \\
&& \Big[\Gamma_{\sigma}(k_0,p_0)f_1(k_0,p_0,|\mathbf{k}|,|\mathbf{p}|)
+\Gamma_{\sigma}(-k_0,p_0)f_2(k_0,p_0,|\mathbf{k}|,|\mathbf{p}|)
\nonumber\\
&& -\Gamma_{\omega}(k_0,p_0)f_3(k_0,p_0,|\mathbf{k}|,|\mathbf{p}|)
-\Gamma_{\omega}(-k_0,p_0)f_4(k_0,p_0,|\mathbf{k}|,|\mathbf{p}|)
\Big].
\end{eqnarray}
The self-consistent integral equations for the vertex functions are
\begin{eqnarray}
\Gamma_{\sigma}(k_0,p_0) &=& 1+\int_0^{+\Lambda_{\Omega}} \frac{dv_0}{2\pi}\int_0^{+\Lambda_{\mathrm{k}}}\frac{\mathbf{v}^2d\mathbf{v}}{2\pi}\Big[f_1(v_0,p_0,\mathbf{v},|\mathbf{p}|=k_{\mathrm{F}}) \Gamma_{\sigma}(k_0,u_0)\Gamma_{\sigma}(v_0,p_0)
\nonumber\\
&& -f_3(v_0,p_0,\mathbf{v},|\mathbf{p}|=k_{\mathrm{F}}) \Gamma_{\omega}(k_0,u_0)\Gamma_{\omega}(v_0,p_0)\Big] \nonumber \\
&&\times \frac{-A_0(u_0,\mathbf{v})A_0(v_0,\mathbf{v}) - A_1(u_0,\mathbf{v})A_1(v_0,\mathbf{v})+A_2(u_0,\mathbf{v})A_2(v_0,\mathbf{v})}{[(A_0(u_0,\mathbf{v}))^2+(A_1(u_0,\mathbf{v}))^2+(A_2(u_0,\mathbf{v}))^2][(A_0(u_0,\mathbf{v}))^2+(A_1(u_0,\mathbf{v}))^2+(A_2(u_0,\mathbf{v}))^2]} \nonumber\\
&& +\int\frac{dv_0}{2\pi}\frac{\mathbf{v}^2d\mathbf{v}}{2\pi}\Big[
f_2(v_0,p_0,\mathbf{v},|\mathbf{p}|=k_{\mathrm{F}})\Gamma_{\sigma}(k_0,u_0^{\prime})\Gamma_{\sigma}(-v_0,p_0) \nonumber\\
&& -f_4(v_0,p_0,\mathbf{v},|\mathbf{p}|=k_{\mathrm{F}})\Gamma_{\omega}(k_0,u_0^{\prime})\Gamma_{\omega}(-v_0,p_0)\Big]
\nonumber \\
&&\times \frac{-A_0(u_0^{\prime},\mathbf{v})A_0(v_0,\mathbf{v})-A_1(u_0^{\prime},\mathbf{v})A_1(v_0,\mathbf{v})+A_2(u_0^{\prime},\mathbf{v})A_2(v_0,\mathbf{v})}{[(A_0(u_0^{\prime},\mathbf{v}))^2+(A_1(u_0^{\prime},\mathbf{v}))^2+(A_2(u_0^{\prime},\mathbf{v}))^2][(A_0(v_0,\mathbf{v}))^2+(A_1(v_0,\mathbf{v}))^2+(A_2(v_0,\mathbf{v}))^2]}, \\
\Gamma_{\omega}(k_0,p_0) &=& 1+\int_0^{+\Lambda_{\Omega}} \frac{dv_0}{2\pi}\int_0^{+\Lambda_{\mathrm{k}}}\frac{\mathbf{v}^2d\mathbf{v}}{2\pi}\Big[f_1(v_0,p_0,\mathbf{v},|\mathbf{p}|=k_{\mathrm{F}}) \Gamma_{\sigma}(k_0,u_0)\Gamma_{\sigma}(v_0,p_0) \nonumber \\
&& -f_3(v_0,p_0,\mathbf{v},|\mathbf{p}|=k_{\mathrm{F}}) \Gamma_{\omega}(k_0,u_0)\Gamma_{\omega}(v_0,p_0)\Big] \nonumber \\
&&\times \frac{-A_0(u_0,\mathbf{v})A_0(v_0,\mathbf{v}) + A_1(u_0,\mathbf{v})A_1(v_0,\mathbf{v})+A_2(u_0,\mathbf{v})A_2(v_0,\mathbf{v})}{[(A_0(u_0,\mathbf{v}))^2+(A_1(u_0,\mathbf{v}))^2+(A_2(u_0,\mathbf{v}))^2][(A_0(v_0,\mathbf{v}))^2+(A_1(v_0,\mathbf{v}))^2+(A_2(v_0,\mathbf{v}))^2]} \nonumber \\
&& +\int\frac{dv_0}{2\pi}\frac{\mathbf{v}^2d\mathbf{v}}{2\pi}\Big[
f_2(v_0,p_0,\mathbf{v},|\mathbf{p}|=k_{\mathrm{F}})\Gamma_{\sigma}(k_0,u_0^{\prime})\Gamma_{\sigma}(-v_0,p_0) \nonumber\\
&& -f_4(v_0,p_0,\mathbf{v},|\mathbf{p}|=k_{\mathrm{F}}) \Gamma_{\omega}(k_0,u_0^{\prime})\Gamma_{\omega}(-v_0,p_0)\Big]
\nonumber\\
&&\times \frac{-A_0(u_0^{\prime},\mathbf{v}) A_0(v_0,\mathbf{v}) + A_1(u_0^{\prime},\mathbf{v})A_1(v_0,\mathbf{v})+A_2(u_0^{\prime},\mathbf{v})A_2(v_0,\mathbf{v})}{[(A_0(u_0^{\prime},\mathbf{v}))^2+(A_1(u_0^{\prime},\mathbf{v}))^2 + (A_2(u_0^{\prime},\mathbf{v}))^2][(A_0(v_0,\mathbf{v}))^2+(A_1(v_0,\mathbf{v}))^2+(A_2(v_0,\mathbf{v}))^2]}.
\end{eqnarray}
Here, $u_0=k_0+v_0-p_0$ and $u_0^{\prime}=k_0-v_0-p_0$. The integral receives contributions only in the region $|u_0| < \Lambda_{\Omega}$ and $|u_0'| < \Lambda_{\Omega}$. Let $\theta_{\mathbf{v},p}$ denote the angle between the momenta $\mathbf{v}$ and $p$. Then the angular integration factors $f_1$--$f_8$ are defined as follows:
\begin{eqnarray}
f_1(v_0,p_0,\mathbf{v},|\mathbf{p}|) &=&	\int_{0}^{\pi} \frac{d\theta_{\mathbf{v},p}}{2\pi}\sin\theta_{\mathbf{v},p} \nonumber\\
&& \times \left[\frac{g_{\sigma}^2}{(v_0-p_0)^2+(\mathbf{v}^2+p^2-2\mathbf{v}p\cos\theta_{\mathbf{v},p})+m_{\sigma}^2}
+\frac{g_{\delta}^2}{(v_0-p_0)^2+(\mathbf{v}^2+p^2-2\mathbf{v}p\cos\theta_{\mathbf{v},p})+m_{\delta}^2}
\right],\nonumber\\
f_2(v_0,p_0,\mathbf{v},|\mathbf{p}|) &=&	\int_{0}^{\pi}\frac{d\theta_{\mathbf{v},p}}{2\pi}\sin\theta_{\mathbf{v},p} \nonumber\\
&& \times \left[\frac{g_{\sigma}^2}{(v_0+p_0)^2 + (\mathbf{v}^2+p^2-2\mathbf{v}p\cos\theta_{\mathbf{v},p})+m_{\sigma}^2}
+\frac{g_{\delta}^2}{(v_0+p_0)^2+(\mathbf{v}^2+p^2-2\mathbf{v}p\cos\theta_{\mathbf{v},p})+m_{\delta}^2}
\right],\nonumber\\
f_3(v_0,p_0,\mathbf{v},|\mathbf{p}|) &=&	\int_{0}^{\pi}\frac{d \theta_{\mathbf{v},p}}{2\pi}\sin\theta_{\mathbf{v},p} \nonumber\\
&& \times \left[\frac{g_{\omega}^2}{(v_0-p_0)^2 + (\mathbf{v}^2+p^2-2\mathbf{v}p\cos\theta_{\mathbf{v},p})+m_{\omega}^2}
+\frac{g_{\rho}^2/4}{(v_0-p_0)^2+(\mathbf{v}^2+p^2-2\mathbf{v}p\cos\theta_{\mathbf{v},p})+m_{\rho}^2}\right],\nonumber\\
f_4(v_0,p_0,\mathbf{v},|\mathbf{p}|) &=&	\int_{0}^{\pi} \frac{d\theta_{\mathbf{v},p}}{2\pi}\sin\theta_{\mathbf{v},p} \nonumber\\
&& \times \left[\frac{g_{\omega}^2}{(v_0+p_0)^2 + (\mathbf{v}^2+p^2-2\mathbf{v}p\cos\theta_{\mathbf{v},p})+m_{\omega}^2}
+\frac{g_{\rho}^2/4}{(v_0+p_0)^2+(\mathbf{v}^2+p^2-2\mathbf{v}p\cos\theta_{\mathbf{v},p})+m_{\rho}^2}\right],\nonumber\\
f_5(v_0,p_0,\mathbf{v},|\mathbf{p}|) &=&	\int_{0}^{\pi} \frac{d\theta_{\mathbf{v},p}}{2\pi}\sin\theta_{\mathbf{v},p} \cos\theta_{\mathbf{v},p}\nonumber\\
&& \times \left[\frac{g_{\sigma}^2}{(v_0-p_0)^2 + (\mathbf{v}^2+p^2-2\mathbf{v}p\cos\theta_{\mathbf{v},p})+m_{\sigma}^2}
+\frac{g_{\delta}^2}{(v_0-p_0)^2+(\mathbf{v}^2+p^2-2\mathbf{v}p\cos\theta_{\mathbf{v},p})+m_{\delta}^2}\right],\nonumber\\
f_6(v_0,p_0,\mathbf{v},|\mathbf{p}|) &=&	\int_{0}^{\pi} \frac{d\theta_{\mathbf{v},p}}{2\pi}\sin\theta_{\mathbf{v},p} \cos\theta_{\mathbf{v},p}\nonumber\\
&& \times \left[\frac{g_{\sigma}^2}{(v_0+p_0)^2 + (\mathbf{v}^2+p^2-2\mathbf{v}p\cos\theta_{\mathbf{v},p})+m_{\sigma}^2}
+\frac{g_{\delta}^2}{(v_0+p_0)^2+(\mathbf{v}^2+p^2-2\mathbf{v}p\cos\theta_{\mathbf{v},p})+m_{\delta}^2}\right], \nonumber\\
f_7(v_0,p_0,\mathbf{v},|\mathbf{p}|) &=&	\int_{0}^{\pi} \frac{d\theta_{\mathbf{v},p}}{2\pi}\sin\theta_{\mathbf{v},p} \cos\theta_{\mathbf{v},p} \nonumber\\
&& \times \left[\frac{g_{\omega}^2}{(v_0-p_0)^2 + (\mathbf{v}^2+p^2-2\mathbf{v}p\cos\theta_{\mathbf{v},p})+m_{\omega}^2}
+\frac{g_{\rho}^2/4}{(v_0-p_0)^2+(\mathbf{v}^2+p^2-2\mathbf{v}p\cos\theta_{\mathbf{v},p})+m_{\rho}^2} \right],\nonumber\\
f_8(v_0,p_0,\mathbf{v},|\mathbf{p}|) &=& \int_{0}^{\pi} \frac{d\theta_{\mathbf{v},p}}{2\pi}\sin\theta_{\mathbf{v},p} \cos\theta_{\mathbf{v},p}\nonumber\\
&& \times \left[\frac{g_{\omega}^2}{(v_0+p_0)^2 + (\mathbf{v}^2+p^2-2\mathbf{v}p\cos\theta_{\mathbf{v},p})+m_{\omega}^2}
+\frac{g_{\rho}^2/4}{(v_0+p_0)^2+(\mathbf{v}^2+p^2-2\mathbf{v}p\cos\theta_{\mathbf{v},p})+m_{\rho}^2}\right].\nonumber
\end{eqnarray}
\end{widetext}

By extracting the physical quantities from the solution for $A_{0,1,2}$, we obtain the renormalization functions $A_{0,1,2}$ mentioned in the main text:
\begin{eqnarray}
A_0/p_0 \to A_0, \quad A_1/|\mathbf{p}| \to A_1, \quad A_2/m_{\mathrm{N}} \to A_2.
\end{eqnarray}

\section{$\beta$ Equilibrium Condition}
\label{sec:appeB}

In the interior of NSs, the dense matter is subjected to the weak interaction, driving the system towards a state of $\beta$ equilibrium. We consider the system at zero temperature, where particles fill states up to their respective Fermi momenta.

\subsection{$\beta$ Equilibrium in the Absence of Muons}

In the low-density regime where the chemical potential of electrons is below the muon rest mass, the lepton sector consists solely of electrons. The condition for  equilibrium, governed by the process $n \leftrightarrow p + e^- + \bar{\nu}_e$, requires the equality of chemical potentials:
\begin{equation}
\mu_n = \mu_p + \mu_e.
\end{equation}
Simultaneously, local charge neutrality imposes the constraint:
\begin{equation}
\rho_p = \rho_e.
\end{equation}
Here, the chemical potentials for nucleons are defined as the single-particle energies at the Fermi surface, incorporating the vector meson potentials. Specifically, for neutrons and protons, we have:
\begin{eqnarray}
\mu_n
&=&	\Bigg\{\sqrt{\frac{(\bar{A}_1^{\mathrm{n}}(|\mathbf{p}|)|\mathbf{p}|)^2}{(\bar{A}_0^{\mathrm{n}}(|\mathbf{p}|))^2}+{m_{\mathrm{n}}^*}^2(|\mathbf{p}|)}\Bigg\}
\Big|_{|\mathbf{p}|=k_{\mathrm{Fn}}}
\nonumber\\&&
+\frac{g_{\omega}^2}{m_{\omega}^2}(\rho_{\mathrm{Bn}}^*+\rho_{\mathrm{Bp}}^*)
-\frac{g_{\rho}^2}{4m_{\rho}^2}(\rho_{\mathrm{Bp}}^*-\rho_{\mathrm{Bn}}^*),
\\
\mu_p
&=&	\Bigg\{\sqrt{\frac{(\bar{A}_1^{\mathrm{p}}(|\mathbf{k}|)|\mathbf{p}|)^2}{(\bar{A}_0^{\mathrm{p}}(|\mathbf{p}|))^2}+{m_{\mathrm{p}}^*}^2(|\mathbf{p}|)}\Bigg\}
\Big|_{|\mathbf{p}|=k_{\mathrm{Fp}}}
\nonumber\\&&
+\frac{g_{\omega}^2}{m_{\omega}^2}(\rho_{\mathrm{Bn}}^*+\rho_{\mathrm{Bp}}^*)
+\frac{g_{\rho}^2}{4m_{\rho}^2}(\rho_{\mathrm{Bp}}^*-\rho_{\mathrm{Bn}}^*).
\end{eqnarray}

For the leptons, treated as free Fermi gases, the number density is related to the Fermi momentum by $\rho_l = k_{\mathrm{Fl}}^3/(3\pi^2)$. Consequently, the electron chemical potential can be expressed directly in terms of the proton density (via charge conservation $\rho_e = \rho_p$):
\begin{equation}
\mu_e = \sqrt{m_e^2 + k_{\mathrm{Fe}}^2} = \sqrt{m_e^2 + (3\pi^2\rho_p)^{2/3}}.
\end{equation}

\subsection{$\beta$ Equilibrium with Muons}

As the density increases, the electron chemical potential rises. Once $\mu_e$ exceeds the muon rest mass $m_\mu$, it becomes energetically favorable for electrons to decay into muons ($e^- \to \mu^- + \bar{\nu}_\mu + \nu_e$). The threshold condition for muon appearance is thus:
\begin{equation}
\mu_e > m_\mu.
\end{equation}
In this regime, the equilibrium conditions extend to include the muon chemical potential $\mu_\mu$:
\begin{equation}
\mu_n = \mu_p + \mu_e = \mu_p + \mu_\mu,
\end{equation}
which implies that the chemical potentials of the leptons must be equal, $\mu_e = \mu_\mu$. The charge neutrality condition is accordingly modified to balance the positive charge of protons against both lepton species:
\begin{equation}
\rho_p = \rho_e + \rho_\mu.
\end{equation}
Using the relation between chemical potential and density for relativistic fermions, $\rho_l = \frac{1}{3\pi^2}(\mu_l^2 - m_l^2)^{3/2}$, the charge conservation equation can be rewritten as a function of $\mu_e$ (since $\mu_\mu = \mu_e$):
\begin{equation}
\rho_p = \frac{(\mu_e^2-m_e^2)^{3/2}}{3\pi^2} + \frac{(\mu_e^2-m_\mu^2)^{3/2}}{3\pi^2}.
\end{equation}
Due to the non-linear dependence of the nucleon chemical potentials on density and the effective masses, this system of equations does not admit a simple analytical solution. Therefore, the composition of the NS matter must be determined numerically by solving the coupled equations for $\mu_n, \mu_p, \mu_e,$ and $\mu_\mu$ self-consistently.

\end{document}